\documentclass[journal]{IEEEtran}
\usepackage{amsmath,amssymb,amsfonts,bm,upgreek,mathrsfs}
\usepackage{graphicx,booktabs,multirow,tabularx,array}
\usepackage{algorithm,algorithmic}
\usepackage[caption=false,font=footnotesize]{subfig}
\usepackage{placeins,cite}
\usepackage{stfloats}
\usepackage[normalem]{ulem}
\usepackage[hidelinks]{hyperref}
\hypersetup{pdftitle={MAPER: Multipath-driven Active Propagation Environment Reconstruction for Wireless Spatial Intelligence},pdfauthor={Meihui Liu and Shu Sun},pdfsubject={},pdfkeywords={},bookmarksnumbered=true}
\allowdisplaybreaks
\begin{document}
\title{MAPER: Multipath-driven Active Propagation Environment Reconstruction for Wireless Spatial Intelligence}
\author{Meihui Liu and Shu Sun\thanks{The authors are with the School of Information Science and Electronic Engineering, Shanghai Jiao Tong University, Shanghai 200240, China. Corresponding author: Shu Sun (e-mail: shusun@sjtu.edu.cn).}}
\maketitle
\begin{abstract}
Wireless spatial intelligence requires environmental
representations that connect physical structures to radio
propagation and sensing/communication decisions. We refer
to the propagation-related attributes and functions of
environmental structures as propagation environment
semantics (PES). In low-altitude integrated sensing and communication
(ISAC), multipath components (MPCs) extracted from received
communication signals provide observations for learning
PES. Efficient reconstruction from these
observations, however, faces two challenges under
limited uncrewed aerial vehicle (UAV) flight and
sensing resources. Existing MPC-based
geometric maps, even with estimated surface extents,
omit local radio-frequency (RF) interaction support
and may therefore predict MPCs from unsupported
surface regions. Informative waypoint selection
also requires quantifying the expected reduction
in map uncertainty from future observations,
including non-detections. To address these challenges, we propose Multipath-driven Active Propagation
Environment Reconstruction (MAPER), which integrates
probabilistic environment mapping, MPC prediction,
and information-guided UAV waypoint selection in
low-altitude ISAC systems.
A recursive Bayesian updater jointly infers reflector
existence, geometry, and local RF support from specular
and diffuse MPCs collected by multiple base stations.
The inferred cell-wise RF-support probabilities characterize
local propagation functionality.
Waypoint selection combines support-aware expected
information gain, evaluated using the map's predictive
observation model, with exploration utility and flight cost. Simulations in a representative urban scene show that
MAPER reaches a common target-facade recall level
using 47.8\% and 17.5\% less flight distance than
two mutual information (MI)-based baselines,
finite-surface mapping and extent mapping with
symmetric positive-definite shape matrices,
respectively. Within a 900~m flight budget, MAPER
retains estimates for all target facades, with
normal and offset miss-penalized geometric
root-mean-square errors of 0.59$^\circ$ and 0.39~m.
The map also improves beam-candidate coverage in
two communication regions without increasing
the ordinary probing budget.
\end{abstract}
\section{Introduction}
\label{sec:introduction}

Reliable wireless connectivity is essential to low-altitude
uncrewed aerial vehicle (UAV) operations in logistics,
inspection, and emergency
response~\cite{wang2025lae,geraci2022future}.
In urban environments, buildings block, reflect, and scatter radio waves, causing propagation paths to vary with the UAV position and thereby affecting channel responses and beam selection. {Wireless spatial intelligence {can help anticipate these variations by using spatial knowledge of the environment to predict observable multipath at new UAV positions and inform} communication and sensing decisions. Existing approaches increasingly exploit multi-modal observations from external sensors, including camera images and {light detection and ranging (LiDAR)} point clouds, to construct geometric scene representations for channel prediction and beam management~\cite{alkhateeb2023deepsense,cheng2024som,xu2023visionbeam,jiang2023lidarbeam}.}  However, the scene geometry inferred from these data does not fully determine the observability of multipath components (MPCs), which also depends on surface properties, operating frequency, and sensing configuration~\cite{hoydis2024learning,wielandner2024mimo,lu2024isac}. {This motivates propagation-oriented environment
reconstruction within wireless spatial intelligence,
where propagation environment semantics (PES) complement
geometric scene descriptions by linking environmental
structures to the MPCs observable under specified
operating conditions.}

{In this context, integrated sensing and communication (ISAC)
provides a means to reconstruct propagation environments
from MPC observations extracted directly from received
communication signals~\cite{liu2022isac,lu2024isac,leitinger2019slam}.} {The delays and arrival angles of these MPCs constrain reflector geometry, while their occurrence under different link geometries provides evidence about which surface regions contribute to observable multipath and thus about their local propagation functionality.} In the uplink setting considered here, these observations are extracted from UAV signals received at base stations (BSs), and their informativeness depends on the UAV position. {With limited flight and sensing resources, these observations
must be acquired selectively to maximize their contribution
to propagation environment reconstruction.}
Motivated by active reconstruction and adaptive sampling in vision, robotics, and radio mapping~\cite{jiang2025fisherrf,li2025activesplat,xu2023efficient,polyzos2024bayesian,chen2026uavaided}, {we formulate
an active propagation environment reconstruction problem
in which the current map estimate guides subsequent
UAV sensing positions.} The resulting closed loop comprises three stages: (I) update the environment map from acquired MPCs; (II) predict MPC observations at candidate UAV positions; and (III) evaluate the expected reconstruction gain of each candidate, select the next position, and acquire new measurements. Closing this loop requires a common probabilistic model
that links environmental structures to MPC observations
and supports map updating, future observation prediction,
and information-gain evaluation under changing
transmitter--receiver geometries.

For map updating in stage (I), multipath-based mapping and simultaneous localization and mapping  provide probabilistic frameworks for inferring environmental structures from MPC observations~\cite{gentner2016channel,leitinger2019slam,mendrzik2019compas,kim2022pmbm}.  A widely used geometric representation is the virtual anchor (VA), defined as the mirror image of a BS across a reflecting plane for a single-bounce specular path. Given the BS position, the VA location determines the position and orientation of the reflecting plane~\cite{leitinger2019slam,kim2022pmbm}. Subsequent extensions accommodate multiple feature types~\cite{li2024multiple} and cooperative inference across multiple sensing nodes~\cite{leitinger2024cooperative}, with experimental studies further demonstrating the feasibility of multipath-based positioning and mapping at millimeter-wave frequencies~\cite{ge2024experimental,rastorgueva2024endtoend}. For multi-BS reconstruction, master virtual anchors  provide a shared surface representation, allowing observations from different BS links and single- or double-bounce paths to jointly constrain common reflector states~\cite{leitinger2023fusion}. Adaptive extensions also incorporate amplitude statistics to estimate time-varying detection probabilities of modeled propagation paths~\cite{li2026adaptive}.

Predicting MPCs in stage~(II) requires more than the position
and orientation of a reflecting plane. A computed specular
reflection point may lie outside the physical wall, producing
a spurious path prediction that can inflate a candidate
position's expected reconstruction gain. Finite-surface
mapping estimates reflector boundaries from accumulated
specular points and uses them to assess reflection
availability~\cite{chu2022joint}. {However, by relying solely
on specular reflections, this approach does not account for
diffuse scattering from non-ideal outdoor building surfaces,
which can also contribute to observable MPCs in realistic
propagation environments~\cite{zhang2026surfaces,liu2026fusion}.
Diffuse MPCs provide complementary spatial evidence beyond
geometry-determined specular reflection points
~\cite{ge2020clustering,wielandner2023multiple}, making them
valuable observations for propagation environment
reconstruction. To exploit the spatial information carried
by multiple MPCs,} extended-object and extended-landmark
methods estimate the spatial extent of a common structure
using predefined shape models or convex hulls
~\cite{zhai2025extended,ge2025beyond}. {Nevertheless, these geometric extent estimates do not explicitly characterize the local propagation functionality of reflector surfaces or its spatial uncertainty. In this work, cell-wise RF support provides a
probabilistic representation of this local propagation
functionality.}
Even within an estimated surface extent, some regions may
not support observable RF interactions. If candidate
prediction treats the entire estimated extent as
interaction-capable, it may favor waypoints whose predicted
reflection points fall in unsupported regions, consuming
flight resources without yielding the anticipated MPCs.
{Jointly exploiting specular and diffuse MPCs can help reveal
previously unobserved reflectors and progressively expand
the inferred RF-supported regions of existing reflectors.
{A cell-wise probabilistic representation of RF support can capture the spatial distribution of contributing surface regions and retain their uncertainty without restricting the support distribution to a predefined global shape.} These considerations motivate a recursive
Bayesian map updater that jointly infers reflector existence,
geometry, and local RF support under uncertain associations
of specular and diffuse MPCs in stage~(I). The resulting
posterior provides a common probabilistic basis for map
updating and MPC prediction under new link geometries.}

{Beyond MPC prediction, stage~(III) requires evaluating
the expected reconstruction value of candidate waypoints.
The multipath-based mapping formulations reviewed above
primarily focus on inference from acquired observations
and do not explicitly address this reconstruction-driven
waypoint selection problem. An expected information-gain
criterion is therefore needed to quantify the expected
reduction in map uncertainty from future MPC observations,
including non-detections, and guide waypoint selection.}

To address these challenges, {we develop \textbf{\uline{M}}ultipath-driven
\textbf{\uline{A}}ctive \textbf{\uline{P}}ropagation \textbf{\uline{E}}nvironment \textbf{\uline{R}}econstruction (MAPER),
an active reconstruction framework for low-altitude ISAC that connects environment mapping, propagation prediction, and sensing decisions to support wireless spatial intelligence.} The main contributions are summarized
as follows:

\begin{itemize}
    \item
  \textbf{We establish an MPC-driven {framework for closed-loop active propagation environment reconstruction.}}
  MAPER uses the {current probabilistic environment map to predict future MPC observations at candidate UAV positions and guide subsequent sensing through information-based waypoint selection. This closes the loop between map updating, observation prediction, and sensing decisions, progressively refining the environment estimate under limited flight resources.}

    \item
    \textbf{We develop a recursive Bayesian map updater for
    active propagation environment reconstruction.}
    We jointly model reflector existence, geometry, and
    local {RF support}, {and formulate} observation likelihoods
    for first-order specular and diffuse MPCs. We derive the
    joint multi-BS posterior and its factor-graph representation
    under uncertain MPC source and propagation-mode associations.
    An online approximation jointly updates reflector existence,
    geometry, and selected support cells, while retaining
    probabilistic descriptions of the remaining regions for
    future observation prediction.

    \item
    \textbf{We derive an information-gain formulation for
    map-guided waypoint selection.}
    Based on the {joint} predictive distribution of future MPC counts
    and delay--angle parameters, the formulation quantifies
    the expected reduction in current-map uncertainty,
    including information {conveyed by} empty observations.
    The resulting information
    score is combined with exploration utility and flight
    cost to guide map refinement and exploration.

\item
\textbf{We demonstrate MAPER's reconstruction and
communication benefits through simulations.}
{Numerical results in a representative urban scene show
that MAPER reaches the peak target-facade recall achieved
by mutual-information (MI)-based finite-surface mapping
(MI-Finite surface) within the 900~m flight budget,
using 47.8\% and 17.5\% less flight distance than
MI-Finite surface and MI-based symmetric positive-definite
(SPD) extent mapping (MI-SPD extent), respectively.
At the same budget, MAPER retains estimates for all
target facades with substantially lower miss-penalized
geometric root-mean-square error (MP-GRMSE).
Its reconstructed map also improves beam-candidate
coverage in two communication regions without increasing
the ordinary probing budget.}
\end{itemize}

\noindent\textbf{Notation.}
Bold symbols denote vectors, matrices, or stacked collections of variables.
{$\mathbf1\{\cdot\}$ is the indicator function.}
The notation $f(\cdot)$ denotes a probability density or mass function,
as appropriate; integration over a mixed continuous--discrete state
includes summation over its discrete coordinates.
A semicolon in a probabilistic expression separates known design
variables or model parameters from random arguments.
{$\log$ denotes the natural logarithm.}

\section{System Model and Problem Formulation}
\label{sec:system-model}

\subsection{Uplink ISAC System and MPC Measurements}
\label{subsec:system-model}

We consider a low-altitude uplink ISAC system comprising
a UAV and $J$ fixed BSs equipped with antenna arrays.
At sensing epoch $n$, the UAV position
$\mathbf u_n\in\mathbb R^3$, its attitude, and the BS
locations $\mathbf p_{\mathrm{BS}}^{(j)}\in\mathbb R^3$,
$j=1,\ldots,J$, are assumed known.
The UAV transmits uplink reference signals reused for
sensing or dedicated dual-functional ISAC waveforms,
which the BSs process to support uplink communication
and extract MPCs for environment reconstruction.
BS $j$ extracts $L_n^{(j)}$ resolvable MPCs, forming
the measurement set
$\mathcal Z_n^{(j)}
=\{\boldsymbol z_{n,l}^{(j)}\}_{l=1}^{L_n^{(j)}}$,
with
$\boldsymbol z_{n,l}^{(j)}
=[\tau_{n,l}^{(j)},\phi_{n,l}^{(j)},
\theta_{n,l}^{(j)}]^{\mathsf T}$.
Here, $\tau_{n,l}^{(j)}$ denotes the propagation delay,
while $\phi_{n,l}^{(j)}\in[-\pi,\pi)$ and
$\theta_{n,l}^{(j)}\in[-\pi/2,\pi/2]$ denote the
BS-side azimuth and elevation angles of arrival,
respectively.
With propagation distance
$d_{n,l}^{(j)}=\mathrm{c}\tau_{n,l}^{(j)}$,
where $\mathrm{c}$ is the speed of light,
$\mathbf R_{n,l}^{(j)}\in\mathbb R^{3\times3}$
denotes the covariance of the associated distance--angle
measurement
$[d_{n,l}^{(j)},\phi_{n,l}^{(j)},
\theta_{n,l}^{(j)}]^{\mathsf T}$.
Environment reconstruction focuses on first-order
 MPCs arising from specular reflections and diffuse
scattering at environmental surfaces.
Higher-order propagation is not explicitly modeled
and may contribute to clutter or model mismatch.

\subsection{Active Reconstruction Problem}
\label{subsec:problem-formulation}

The active reconstruction problem is to improve
the propagation environment map by adaptively selecting
UAV sensing positions under a limited flight budget.
At sensing epoch $n$, the current map posterior
is used to predict MPC observations at candidate
positions and evaluate their expected information gain.
To balance information acquisition, exploration,
and flight expenditure, the utility of a candidate
position $\mathbf u$ is defined as
\begin{equation}
\label{eq:waypoint-utility}
\mathcal U_n(\mathbf u)
=
\mathcal I_n(\mathbf u)
+
\lambda_{\mathrm{exp}}
\mathcal V_{\mathrm{exp},n}(\mathbf u)
-
\lambda_{\mathrm{fly}}
\mathcal C_{\mathrm{fly},n}(\mathbf u),
\end{equation}
where $\mathcal I_n(\mathbf u)$ denotes the expected
information gain about the current map,
$\mathcal V_{\mathrm{exp},n}(\mathbf u)$ encourages
sampling in insufficiently explored regions, and
$\mathcal C_{\mathrm{fly},n}(\mathbf u)$ represents
the flight cost from the current position $\mathbf u_n$
to the candidate position $\mathbf u$.
The nonnegative weights $\lambda_{\mathrm{exp}}$
and $\lambda_{\mathrm{fly}}$ control the tradeoff
among these objectives.

{{For flight safety, the UAV performs short-range monostatic sensing using its ISAC transceiver to detect nearby obstacles and update a navigation map. Due to its limited sensing resolution, the resulting map provides only coarse local obstacle information for constraining feasible sensing positions under flight-safety and motion requirements, rather than the accurate reflector geometry required for propagation environment reconstruction.}}
Let $\mathcal W_n^{\mathrm{feas}}$ denote the set
of candidate positions satisfying the sensing,
motion, flight-safety, and remaining-budget constraints.
The next sensing position is selected as
\begin{equation}
\label{eq:waypoint-selection}
\mathbf u_{n+1}^{\star}
=
\arg\max_{\mathbf u\in\mathcal W_n^{\mathrm{feas}}}
\mathcal U_n(\mathbf u).
\end{equation}
After reaching $\mathbf u_{n+1}^{\star}$,
the newly acquired multi-BS MPC measurements
are used to update the map posterior, which guides
the next sensing decision.

\section{Geometry- and RF-Support-Aware MPC Modeling}
\label{sec:framework}

{This section establishes the probabilistic representation
of propagation environment semantics used in MAPER and
the corresponding MPC observation models. For each
reflector, we jointly represent its existence, geometry,
and local RF support. Reflector existence and geometry
identify the physical surface and its spatial location,
while cell-wise RF-support states describe the local
propagation functionality of the surface. Their posterior
probabilities quantify uncertainty about which surface
regions support RF interactions, conditioned on reflector
existence. The resulting shared state and BS-specific
observation models provide the basis for the joint
Bayesian reconstruction developed in Sec.~\ref{sec:rf-support}.}

\begin{figure*}[!t]
  \centering
  \includegraphics[width=\textwidth]{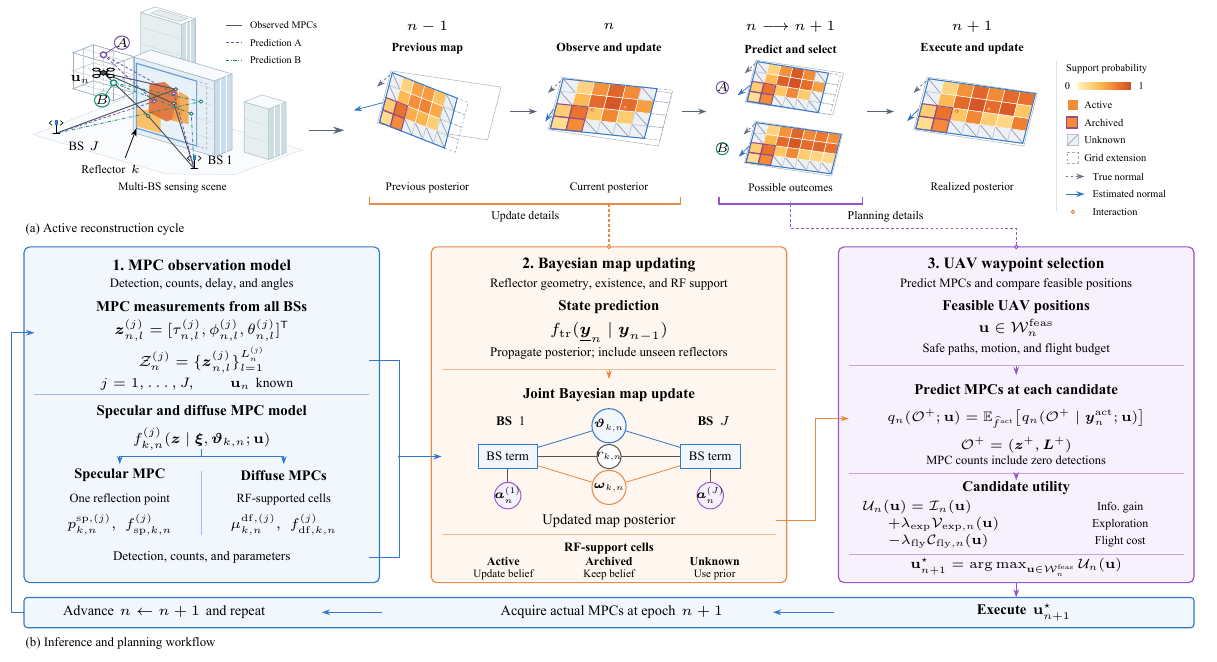}
  \caption{{Overview of MAPER for closed-loop active reconstruction
of reflector geometry and RF support.
(a) Multi-BS MPC sensing and reflector-map evolution.
Cell colors indicate RF-support probabilities conditioned
on reflector existence, and candidate maps illustrate
possible outcomes of future observations. True reflector
geometry is shown for reference.
(b) Observation modeling, recursive Bayesian map updating,
and UAV waypoint selection. The current map posterior
predicts future MPC observations, including non-detections,
at feasible candidate positions. The expected information
gain is combined with exploration value and flight cost
to select the next waypoint. Newly acquired MPCs update
the map and complete the reconstruction loop.}}
  \label{fig:active-reconstruction-overview}
\end{figure*}

\subsection{Latent Reflector State Representation}
\label{subsec:joint-map-representation}

Let $k$ index a potential physical reflector, such as a planar
building facade or a locally planar part of a facade. Its full state at sensing
epoch $n$ is
$\boldsymbol y_{k,n}=(\boldsymbol\vartheta_{k,n},r_{k,n},
\boldsymbol\omega_{k,n})$, where $\boldsymbol\vartheta_{k,n}$
describes its geometry, $r_{k,n}\in\{0,1\}$ indicates its existence,
and $\boldsymbol\omega_{k,n}$ is its binary spatial RF-support
configuration. This physical state is shared by all BSs.
The plane geometry is parameterized by
$\boldsymbol\vartheta_{k,n}
=[\varphi_{k,n},\psi_{k,n},\delta_{k,n}]^{\mathsf T}$.
The angles $\varphi_{k,n}$ and $\psi_{k,n}$ are the azimuth and
elevation of the unit normal
$\boldsymbol n_{k,n}
=[\cos\psi_{k,n}\cos\varphi_{k,n},
\cos\psi_{k,n}\sin\varphi_{k,n},
\sin\psi_{k,n}]^{\mathsf T}$,
and $\delta_{k,n}$ is the signed perpendicular offset from the
global origin. The plane is therefore
$\Pi_{k,n}=\{\boldsymbol s\in\mathbb R^3:
\boldsymbol n_{k,n}^{\mathsf T}\boldsymbol s=\delta_{k,n}\}$.

The local RF support is represented in a Cartesian
coordinate system on the reflector plane.
Its origin is
$\boldsymbol o_k(\boldsymbol\vartheta_{k,n})
=\delta_{k,n}\boldsymbol n_{k,n}$,
the point closest to the global origin.
The matrix
$\mathbf B_k(\boldsymbol\vartheta_{k,n})
=[\boldsymbol e_{k,1,n},\boldsymbol e_{k,2,n}]
\in\mathbb R^{3\times2}$
contains two mutually orthogonal unit vectors tangent
to the plane, which define its local coordinate axes.
We choose
$\boldsymbol e_{k,1,n}
=[-\sin\varphi_{k,n},\,\cos\varphi_{k,n},\,0]^{\mathsf T}$
and
$\boldsymbol e_{k,2,n}
=[-\sin\psi_{k,n}\cos\varphi_{k,n},\,
-\sin\psi_{k,n}\sin\varphi_{k,n},\,
\cos\psi_{k,n}]^{\mathsf T}$.
Thus, $\mathbf B_k^{\mathsf T}\mathbf B_k=\mathbf I_2$
and
$\boldsymbol n_{k,n}^{\mathsf T}\mathbf B_k=\mathbf0^{\mathsf T}$.
For a vertical normal, i.e.,
$\psi_{k,n}=\pm\pi/2$, the azimuth is indeterminate;
we adopt $\varphi_{k,n}=0$ to fix the tangent axes.
This coordinate convention is used consistently across
all BSs and sensing epochs.
A local coordinate
$\boldsymbol\xi=[\xi_1,\xi_2]^{\mathsf T}$
specifies displacements along these axes and maps to
\begin{equation}
\label{eq:plane-local-coordinates}
\boldsymbol s_k(\boldsymbol\xi;\boldsymbol\vartheta_{k,n})
=
\boldsymbol o_k(\boldsymbol\vartheta_{k,n})
+
\mathbf B_k(\boldsymbol\vartheta_{k,n})\boldsymbol\xi.
\end{equation}
To facilitate cellwise representation and Bayesian
updating, we discretize the local plane using a rectangular
grid with fixed cell dimensions $\Delta_1,\Delta_2$.
Let $\mathcal G_k$ index the grid cells, and let
$\mathcal C_{k,c}$ denote the local region of cell
$c\in\mathcal G_k$.
The grid can be expanded by adding cells while
preserving existing cell boundaries and indices
in the plane-local coordinates, as illustrated in
Fig.~\ref{fig:active-reconstruction-overview}(a).
For a present reflector, each cell is assigned a binary
variable $\omega_{k,c,n}\in\{0,1\}$, where
$\omega_{k,c,n}=1$ indicates that the cell supports
RF interactions. {These cell-wise states provide the concrete representation
of local propagation functionality considered in this
work. Their posterior probabilities quantify whether
individual surface regions support RF interactions,
conditioned on reflector existence.}
Collecting these variables gives the support configuration
$\boldsymbol\omega_{k,n}
=[\omega_{k,c,n}]_{c\in\mathcal G_k}$,
with $C_k=|\mathcal G_k|$ cells in a fixed ordering.
Whether an interaction from a supported cell is detected
under a particular UAV--BS geometry is determined
by the observation model in the next subsection.

\subsection{Specular and Diffuse MPC Observation Models}
\label{subsec:joint-observation-model}

{Given a reflector state and UAV position, we model the MPC
observations at each BS. The model specifies the delay--angle
parameters associated with surface interactions and
characterizes the occurrence and parameter distributions
of specular and diffuse MPCs.}

For an interaction at
$\boldsymbol s_k=\boldsymbol s_k
(\boldsymbol\xi;\boldsymbol\vartheta_{k,n})$,
the UAV--surface--BS path length determines the propagation
delay, while the direction from the BS to the interaction
point determines the arrival angles. The corresponding
noiseless MPC parameter vector is
\begin{equation}
\label{eq:surface-parameter-prediction}
\begin{aligned}
&\widehat{\boldsymbol z}_{k,n}^{(j)}
(\boldsymbol\xi\mid\boldsymbol\vartheta_{k,n};\mathbf u)
\\
&=
\Bigl[
\frac{
\|\mathbf u-\boldsymbol s_k\|
+\|\boldsymbol s_k-\mathbf p_{\mathrm{BS}}^{(j)}\|
}{\mathrm c},
\quad
\operatorname{az}_j
(\boldsymbol s_k-\mathbf p_{\mathrm{BS}}^{(j)}),
\\ &\qquad
\operatorname{el}_j
(\boldsymbol s_k-\mathbf p_{\mathrm{BS}}^{(j)})
\Bigr]^{\mathsf T},
\end{aligned}
\end{equation}
where $\operatorname{az}_j$ and $\operatorname{el}_j$
give the azimuth and elevation in the calibrated coordinate
frame of BS $j$. Conditional on detection and resolution,
the MPC parameter uncertainty is described by the normalized
Gaussian-shaped kernel
\begin{equation}
\label{eq:normalized-parameter-kernel}
f_{k,n}^{(j)}
(\boldsymbol z\mid\boldsymbol\xi,
\boldsymbol\vartheta_{k,n};\mathbf u)
=
\frac{
\exp\!\left[
-\tfrac12\boldsymbol\Delta^{\mathsf T}
(\boldsymbol\Sigma_{\tau,n}^{(j)})^{-1}
\boldsymbol\Delta
\right]}
{Q_{k,n}^{(j)}
(\boldsymbol\xi,\boldsymbol\vartheta_{k,n};\mathbf u)},
\end{equation}
where
$\boldsymbol\Delta
=[\tau-\widehat\tau,\,
\operatorname{wrap}(\phi-\widehat\phi),\,
\theta-\widehat\theta]^{\mathsf T}$,
and $\operatorname{wrap}(\cdot)$ maps azimuth residuals
to $[-\pi,\pi)$.
The constant $Q_{k,n}^{(j)}$ normalizes the kernel over
the admissible delay--angle domain.
The calibrated delay--angle covariance
$\boldsymbol\Sigma_{\tau,n}^{(j)}$ characterizes
the MPC parameter measurement uncertainty.

For specular reflection, the interaction point is determined
by the reflector plane and UAV--BS geometry. Mirroring BS $j$
across the plane gives the corresponding VA
\begin{equation}
\boldsymbol x_{k,n}^{(j)}
=G_j(\boldsymbol\vartheta_{k,n})
=\mathbf p_{\mathrm{BS}}^{(j)}
+2(\delta_{k,n}
-\boldsymbol n_{k,n}^{\mathsf T}\mathbf p_{\mathrm{BS}}^{(j)})
\boldsymbol n_{k,n}.
\end{equation}
The intersection of the UAV--VA line with the plane is
\begin{equation}
\label{eq:specular-interaction-point}
\begin{aligned}
\alpha_{k,n}^{(j)}
=
\frac{
\delta_{k,n}-\boldsymbol n_{k,n}^{\mathsf T}\mathbf u}
{\boldsymbol n_{k,n}^{\mathsf T}
(\boldsymbol x_{k,n}^{(j)}-\mathbf u)},\quad
\boldsymbol s_{k,n}^{\mathrm{sp},(j)}
=
\mathbf u+\alpha_{k,n}^{(j)}
(\boldsymbol x_{k,n}^{(j)}-\mathbf u).
\end{aligned}
\end{equation}
We set $v^{(j)}_
{k,n} = 1$ when the denominator is nonzero and $0<\alpha_{k,n}^{(j)}<1$, and zero otherwise.
Its local coordinate
$
\boldsymbol\xi_{k,n}^{*,(j)}
=
\mathbf B_k^{\mathsf T}
(\boldsymbol s_{k,n}^{\mathrm{sp},(j)}-\boldsymbol o_k)
$
identifies the corresponding support cell
$c_{k,n}^{*,(j)}$. We model at most one dominant
specular MPC per reflector, BS, and sensing epoch.
The occurrence probability of the specular MPC is modeled as
{
\begin{equation}
\label{eq:specular-detection-probability}
\begin{aligned}
p_{k,n}^{\mathrm{sp},(j)}
(\boldsymbol y_{k,n};\mathbf u)
={}&r_{k,n}
v_{k,n}^{(j)}(\boldsymbol\vartheta_{k,n};\mathbf u)
q_{k,n}^{(j)}(\boldsymbol\xi_{k,n}^{*,(j)};\mathbf u)
\\ &\quad\times\omega_{k,c_{k,n}^{*,(j)},n}
\eta_{k,n}^{(j)}(\boldsymbol\vartheta_{k,n};\mathbf u),
\end{aligned}
\end{equation}
}
{where} $v_{k,n}^{(j)}$ indicates geometric validity,
and $q_{k,n}^{(j)}(\boldsymbol\xi;\mathbf u)\in\{0,1\}$
indicates whether both propagation segments, from the UAV
to the interaction point and from the interaction point to
BS $j$, are unobstructed according to the local safety map.
The binary variable $\omega_{k,c_{k,n}^{*,(j)},n}$
specifies the RF support of the specular interaction cell.
The effective detection probability $\eta_{k,n}^{(j)}\in[0,1]$ characterizes the probability that a supported MPC with valid reflection geometry and visible propagation paths is detected and resolved under the considered sensing conditions.
It is modeled as a parameterized response to the propagation
geometry and sensing configuration
$
\eta_{k,n}^{(j)}
=
\eta_{\max}
a(\boldsymbol\chi_{k,n}^{(j)};\boldsymbol\beta_\eta),
$
where $\boldsymbol\chi_{k,n}^{(j)}$ collects the relevant
propagation and sensing conditions,
$a(\cdot;\boldsymbol\beta_\eta)\in[0,1]$ is a normalized
response function, and $\boldsymbol\beta_\eta$ denotes
its model parameters. For example, a distance-dependent
response can be modeled as
$
a(L_{k,n}^{(j)};L_0)
=
\exp\left[
-\left({L_{k,n}^{(j)}}/{L_0}\right)^2
\right],
$
where $L_{k,n}^{(j)}$ is the total propagation path length
and $L_0$ controls the decay rate. The response parameters
can be calibrated using measured or ray-traced detection
statistics under the considered sensing conditions. The sensing conditions may include receiver sensitivity, beam coverage, and {MPC resolution requirements}, which are reflected in the calibrated detection response.
Additional geometric, material, and receiver descriptors
can be incorporated to characterize more complex
propagation environments.
The corresponding specular MPC parameter likelihood is
obtained by evaluating the common measurement kernel
at the specular interaction point
\begin{equation}
\label{eq:specular-parameter-density}
f_{\mathrm{sp},k,n}^{(j)}
(\boldsymbol z\mid\boldsymbol\vartheta_{k,n};\mathbf u)
=
f_{k,n}^{(j)}
(\boldsymbol z\mid
\boldsymbol\xi_{k,n}^{*,(j)},
\boldsymbol\vartheta_{k,n};\mathbf u).
\end{equation}

Diffuse MPCs may originate from multiple locations within RF-supported regions, forming a spatially distributed set of propagation components~\cite{Turin1972}. We characterize their spatial contributions using a nonnegative intensity function ${\nu_{k,n}^{\mathrm{df},(j)}}(\boldsymbol\xi\mid\boldsymbol\vartheta_{k,n};\mathbf u)$, following the spatial point-process representation~\cite{Stoyan1995}, which describes the expected number of detected and resolved diffuse MPCs at BS $j$ per unit surface area and sensing epoch, conditional on local RF support.
For cell $\mathcal C_{k,c}$, integrating the spatial
intensity gives the expected MPC count conditional
on cell support
$
\gamma_{k,c,n}^{(j)}
(\boldsymbol\vartheta_{k,n};\mathbf u)
=
\int_{\mathcal C_{k,c}}
{\nu_{k,n}^{\mathrm{df},(j)}}
(\boldsymbol\xi\mid\boldsymbol\vartheta_{k,n};\mathbf u)
\,\mathrm d\boldsymbol\xi.
$
For $\gamma_{k,c,n}^{(j)}>0$, the corresponding
normalized single-MPC parameter density is
$
f_{\mathrm{df},k,c,n}^{(j)}
(\boldsymbol z\mid\boldsymbol\vartheta_{k,n};\mathbf u)
=
{1}/{\gamma_{k,c,n}^{(j)}}
\int_{\mathcal C_{k,c}}
{\nu_{k,n}^{\mathrm{df},(j)}}
(\boldsymbol\xi\mid\boldsymbol\vartheta_{k,n};\mathbf u)
f_{k,n}^{(j)}
(\boldsymbol z\mid\boldsymbol\xi,
\boldsymbol\vartheta_{k,n};\mathbf u)
\,\mathrm d\boldsymbol\xi.
$
Thus, the cell-wise rate determines the expected
number of diffuse MPCs, while the normalized density
describes their delay--angle parameters.
Summing over RF-supported cells yields the diffuse MPC
observation intensity and expected count
\begin{equation}
\label{eq:diffuse-measurement-intensity}
\begin{aligned}
\lambda_{k,n}^{\mathrm{df},(j)}
(\boldsymbol z\mid\boldsymbol y_{k,n};\mathbf u)
&=
r_{k,n}\sum_{c\in\mathcal G_k}
\omega_{k,c,n}\gamma_{k,c,n}^{(j)}\\ &\quad\times
f_{\mathrm{df},k,c,n}^{(j)}
(\boldsymbol z\mid\boldsymbol\vartheta_{k,n};\mathbf u),\\
\mu_{k,n}^{\mathrm{df},(j)}
(\boldsymbol y_{k,n};\mathbf u)
&=
r_{k,n}\sum_{c\in\mathcal G_k}
\omega_{k,c,n}\gamma_{k,c,n}^{(j)}
(\boldsymbol\vartheta_{k,n};\mathbf u).
\end{aligned}
\end{equation}
The RF-support configuration is shared across BSs
and propagation modes, representing a common spatial
property of each reflecting plane. The BS-specific
sensing geometry and path visibility determine the
corresponding specular detection probabilities and
diffuse MPC intensities. Consequently, specular and
diffuse observations from multiple BSs jointly
contribute to the inference of the same RF-support
configuration.
For $\mu_{k,n}^{\mathrm{df},(j)}>0$, normalizing the
observation intensity gives the conditional parameter
density for diffuse MPCs:
\begin{equation}
\label{eq:diffuse-single-mpc-density}
f_{\mathrm{df},k,n}^{(j)}
(\boldsymbol z\mid\boldsymbol y_{k,n};\mathbf u)
=
\frac{
\lambda_{k,n}^{\mathrm{df},(j)}
(\boldsymbol z\mid\boldsymbol y_{k,n};\mathbf u)}
{\mu_{k,n}^{\mathrm{df},(j)}
(\boldsymbol y_{k,n};\mathbf u)}.
\end{equation}
{Conditional on $\boldsymbol y_{k,n}$ and $\mathbf u$,
the diffuse MPC count follows a Poisson distribution
with mean $\mu_{k,n}^{\mathrm{df},(j)}$.
Given this count, the MPC parameters are conditionally
independent with density $f_{\mathrm{df},k,n}^{(j)}$
\cite{GarciaFernandez2023General}.
Measurements of building-surface diffuse scattering reveal
material- and frequency-dependent directive characteristics
{\cite{DegliEsposti2007,zhang2026surfaces}}.
Motivated by these observations, the specular interaction
point provides a reference location for parameterizing
the spatial distribution of diffuse MPC contributions,
which we model using a truncated Gaussian profile
\begin{equation}
\label{eq:diffuse-spatial-illumination}
g_R(\boldsymbol\xi-\boldsymbol\xi_{\mathrm{sp}}^{(j)})
=
\frac{
\exp\!\left(
-\frac{\|\boldsymbol\xi-\boldsymbol\xi_{\mathrm{sp}}^{(j)}\|^2}
{2\sigma_s^2}
\right)}
{2\pi\sigma_s^2
\left[1-\exp\left(-\frac{R^2}{2\sigma_s^2}\right)\right]}
\mathbf 1_{\{
\|\boldsymbol\xi-\boldsymbol\xi_{\mathrm{sp}}^{(j)}\|
\le R\}}.
\end{equation}
where
$\boldsymbol\xi_{\mathrm{sp}}^{(j)}
=\boldsymbol\xi_{k,n}^{*,(j)}$
is the local coordinate of the specular interaction
point, $\sigma_s$ controls the spatial spread, and $R$
determines the extent of the contributing region.
The resulting spatial intensity is
$
{\nu_{k,n}^{\mathrm{df},(j)}}
(\boldsymbol\xi\mid\boldsymbol\vartheta_{k,n};\mathbf u)
={}
\lambda_{\mathrm{df},0}
a(\boldsymbol\chi_{k,n}^{(j)};\boldsymbol\beta_\eta)
g_R(\boldsymbol\xi-\boldsymbol\xi_{\mathrm{sp}}^{(j)})
q_{k,n}^{(j)}(\boldsymbol\xi;\mathbf u),
$
where $\lambda_{\mathrm{df},0}$ controls the overall
diffuse MPC intensity, and the geometry-dependent response
accounts for the variation in observable MPC contributions
with the sensing configuration. The spatial profile
determines their distribution over the reflecting plane,
while $q_{k,n}^{(j)}$ accounts for path visibility.}

\section{Recursive Bayesian Environment Reconstruction}
\label{sec:rf-support}

{Building on the MPC observation models in
Sec.~\ref{sec:framework}, this section develops a
recursive Bayesian framework for jointly inferring
reflector existence, geometry, and RF support from
multi-BS observations. We first formulate reflector
state evolution and joint source--mode associations,
and then derive the corresponding joint posterior
and its factor-graph representation. The resulting
joint belief enables information fusion across BSs
and successive sensing epochs. Finally, we introduce
an online representation that manages active and
inactive support variables while retaining the
full-state model as the reference for inference.}

\subsection{State Evolution and Association Variables}
\label{subsec:state-association}

The $K_{n-1}$ reflector hypotheses retained from epoch $n-1$ are
called legacy reflectors. Their current states are collected in
$\underline{\boldsymbol y}_n$, with $\underline K_n=K_{n-1}$.
Each state retains the definition
$\boldsymbol y_{k,n}=(\boldsymbol\vartheta_{k,n},r_{k,n},
\boldsymbol\omega_{k,n})$ from Subsection~\ref{subsec:joint-map-representation}
and is shared by all BSs. Assuming conditionally independent
transitions across reflectors gives
\begin{equation}
\label{eq:legacy-state-transition}
f_{\mathrm{tr}}(\underline{\boldsymbol y}_n\mid\boldsymbol y_{n-1})
=\prod_{k=1}^{\underline K_n}
f_{\mathrm{tr},k,n}(\underline{\boldsymbol y}_{k,n}\mid\boldsymbol y_{k,n-1}).
\end{equation}
For compactness, write
$\boldsymbol\upsilon_{k,n}=(\boldsymbol\vartheta_{k,n},
\boldsymbol\omega_{k,n})$. For a previously present reflector,
$f_{\mathrm{tr},k,n}$ assigns survival probability $P_s$ to the
joint geometry--support transition density $f_{\mathrm T,k,n}$ and
disappearance probability $1-P_s$ to a normalized auxiliary density
$f_{\mathrm d,k}$ for the absent state. For a previously absent
reflector, it assigns birth probability $P_b$ to the joint
geometry--support birth density $f_{\mathrm B,k,n}$ and probability
$1-P_b$ to the same absent-state auxiliary density.
For the static environment considered here, we use $P_s=1$,
$P_b=0$, and a transition $f_{\mathrm T,k,n}$ that preserves geometry
and support.

Current MPCs may originate from legacy reflectors, reflectors
that have not been detected at any previous sensing epoch,
or clutter. Since the measurements identify neither their originating
reflector nor their propagation mode, both uncertainties are
represented by latent association variables.
For MPC $l$ at BS $j$, with
$L_n^{(j)}=|\mathcal Z_n^{(j)}|$, define the joint source-and-mode
association variable
\begin{equation}
\label{eq:source-mode-association}
a_{l,n}^{(j)}
=(b_{l,n}^{(j)},\zeta_{l,n}^{(j)}),
\qquad l=1,\ldots,L_n^{(j)}.
\end{equation}
The source label $b=0$ denotes clutter and $b=k>0$ a reflector.
The propagation mode is
$\zeta\in\{0,\mathrm{sp},\mathrm{df}\}$, where
$\mathrm{sp}$ and $\mathrm{df}$ denote specular reflection and
diffuse scattering, respectively, and
$b=0\Leftrightarrow\zeta=0$.
Collect these variables as
$\boldsymbol a_n=(\boldsymbol a_n^{(1)},\ldots,
\boldsymbol a_n^{(J)})$, where
$\boldsymbol a_n^{(j)}
=(a_{1,n}^{(j)},\ldots,a_{L_n^{(j)},n}^{(j)})$.
Each reflector may explain several diffuse MPCs but at most one
main specular MPC per BS and epoch.
To label potential new reflectors consistently across BSs,
fix a state-independent enumeration at each BS and concatenate
the measurement lists in BS order. Define
\begin{equation}
\label{eq:global-measurement-index}
\begin{gathered}
M_n=\sum_{j=1}^{J}L_n^{(j)},\qquad
\iota_n(j,l)=l+\sum_{i<j}L_n^{(i)},\\
(j_{n,s},l_{n,s})=\iota_n^{-1}(s).
\end{gathered}
\end{equation}
Here, $M_n$ counts all acquired MPCs, including those from legacy
reflectors and clutter. Reserve one potential new-reflector slot
$\overline{\boldsymbol y}_{s,n}$ for each global index
$s=1,\ldots,M_n$, with existence indicator $\overline r_{s,n}$
and map index $k_s=\underline K_n+s$.
Before pruning,
$K_n=\underline K_n+M_n$ counts all present and absent slots, and
$\boldsymbol y_n=(\underline{\boldsymbol y}_n,\overline{\boldsymbol y}_n)$.
Several MPCs may originate from the same new reflector.
Thus, the number of newly detected reflectors is
\begin{equation}
\label{eq:new-reflector-count}
K_{\mathrm N,n}
=\sum_{s=1}^{M_n}\overline r_{s,n},
\qquad 0\le K_{\mathrm N,n}\le M_n.
\end{equation}
Given the MPC measurements acquired at epoch $n$, $M_n$ is fixed, whereas
$K_{\mathrm N,n}$ is inferred jointly with reflector states
and associations.
A present new slot is indexed by its smallest associated
global MPC index. The canonical labeling rule is
\begin{equation}
\label{eq:minimum-index-rule}
b_{l,n}^{(j)}
\in\{0,\ldots,\underline K_n+\iota_n(j,l)\},
\quad
\overline r_{s,n}=1
\ \Longleftrightarrow\
b_{l_{n,s},n}^{(j_{n,s})}=k_s.
\end{equation}
For an MPC with global index $m=\iota_n(j,l)$,
$b_{l,n}^{(j)}=0$ denotes clutter, while
$1\le b_{l,n}^{(j)}\le\underline K_n$ assigns it to a legacy
hypothesis retained from the previous epoch.
A value $b_{l,n}^{(j)}=k_s=\underline K_n+s$, with
$1\le s\le m$, assigns it to a new-reflector hypothesis whose
smallest associated MPC index is $s$.
Thus, $s=m$ initiates a new hypothesis, whereas $s<m$ associates
the MPC with a new hypothesis initiated by an earlier-indexed
MPC at the same sensing epoch, possibly at another BS.
These values represent alternative source explanations;
each MPC has only one source in a given association configuration.
An absent slot cannot explain any MPC.
The enumeration determines labels, while source assignments and
new-slot existence states are inferred jointly.

\subsection{Joint Posterior Decomposition and Factorization}
\begin{figure*}[!b]
\normalsize
\hrule height 0.4pt\relax
\begin{equation}\tag{19}
\label{eq:canonical-new-state-count-joint}
\begin{aligned}
f(\overline{\boldsymbol y}_t,\boldsymbol a_t,\boldsymbol L_t
 \mid\underline{\boldsymbol y}_t;\mathbf u_t,\beta_t)
&=\frac{\exp[-\mu_{\mathrm N,t}(\mathbf u_{0:t})]}{\prod_{j=1}^{J}L_t^{(j)}!}
 \chi_{\mathrm{reg},t}(\overline{\boldsymbol r}_t,\boldsymbol a_t;
 \underline K_t,\boldsymbol L_t)
 \chi_{\mathrm{sp},t}(\boldsymbol a_t;K_t,\boldsymbol L_t)
 \prod_{\substack{1\le s\le M_t\\\overline r_{s,t}=1}}
 \beta_t(\overline{\boldsymbol\upsilon}_{s,t};\mathbf u_{0:t-1})\\
&\hspace{0.5em}\times
 \prod_{\substack{1\le s\le M_t\\\overline r_{s,t}=0}}
 f_{\mathrm d,k_{t,s}}(\overline{\boldsymbol\upsilon}_{s,t})
 \prod_{j=1}^{J}\Bigg\{
 \exp\!\left[-\mu_{\mathrm{fa},t}^{(j)}(\mathbf u_t)
 -\sum_{k=1}^{K_t}\mu_{k,t}^{\mathrm{df},(j)}(\boldsymbol y_{k,t};\mathbf u_t)\right]\\
&\hspace{0.5em}\times
 \prod_{\substack{1\le l\le L_t^{(j)}\\b_{l,t}^{(j)}=0}}
 \mu_{\mathrm{fa},t}^{(j)}(\mathbf u_t)
 \prod_{\substack{1\le k\le K_t\\d_{k,t}^{(j)}(\boldsymbol a_t^{(j)})=0}}
 [1-p_{k,t}^{\mathrm{sp},(j)}(\boldsymbol y_{k,t};\mathbf u_t)]
 \prod_{k=1}^{K_t}
 \prod_{\substack{1\le l\le L_t^{(j)}\\a_{l,t}^{(j)}=(k,\mathrm{sp})}}
 p_{k,t}^{\mathrm{sp},(j)}(\boldsymbol y_{k,t};\mathbf u_t)\\
&\hspace{0.5em}\times\prod_{k=1}^{K_t}
 \prod_{\substack{1\le l\le L_t^{(j)}\\a_{l,t}^{(j)}=(k,\mathrm{df})}}
 \mu_{k,t}^{\mathrm{df},(j)}(\boldsymbol y_{k,t};\mathbf u_t)\Bigg\}.
\end{aligned}
\end{equation}
\hrule height 0.4pt\relax
\end{figure*}
\label{subsec:posterior-likelihood}
\label{subsec:final-factorization}

The association variables connect the MPC observations
to the map by jointly representing the
reflector states and the possible origins of the
observed MPCs. For each $t\le n$, we use the preceding
definitions with $n$ replaced by $t$ and
$k_{t,s}=\underline K_t+s$. Let
$\boldsymbol z_t=(\boldsymbol z_t^{(1)},\ldots,
\boldsymbol z_t^{(J)})$ denote the MPC parameter lists
under the exchangeable ordering, and let
$\boldsymbol L_t=(L_t^{(1)},\ldots,L_t^{(J)})$
collect their lengths.

Let $f(\boldsymbol y_0)$ denote
the initial joint prior of the reflector hypotheses
represented in the initial map. The remaining intensity
of the initially undetected reflector population before
epoch $t$ is denoted by
$\beta_t(\boldsymbol\upsilon;\mathbf u_{0:t-1})$,
where $\boldsymbol\upsilon=(\boldsymbol\vartheta,
\boldsymbol\omega)$ parameterizes the geometry and
RF support of a present reflector.
Applying Bayes' rule and using the Markov state
transition and conditional observation models, we
obtain the joint posterior over the reflector-state
trajectory, MPC associations, and observation counts in the following form
\begin{equation}
\label{eq:joint-belief-update}
\begin{aligned}
&f(\boldsymbol y_{0:n},\boldsymbol a_{1:n},
\boldsymbol L_{1:n}
\mid\boldsymbol z_{1:n};\mathbf u_{0:n})\\
&\quad\propto
f(\boldsymbol y_{0:n},\boldsymbol a_{1:n},
\boldsymbol L_{1:n};
\mathbf u_{0:n})\,
\\ &\qquad\times f(\boldsymbol z_{1:n}
\mid\boldsymbol y_{0:n},\boldsymbol a_{1:n},
\boldsymbol L_{1:n};\mathbf u_{0:n})\\
&\quad=f(\boldsymbol y_0)\prod_{t=1}^{n}
f_{\mathrm{tr}}(\underline{\boldsymbol y}_t
\mid\boldsymbol y_{t-1})
\\ &\qquad\times f(\overline{\boldsymbol y}_t,\boldsymbol a_t,
\boldsymbol L_t
\mid\underline{\boldsymbol y}_t;
\mathbf u_t,\beta_t)\,
\\ &\qquad\times f(\boldsymbol z_t
\mid\boldsymbol y_t,\boldsymbol a_t,
\boldsymbol L_t;\mathbf u_t).
\end{aligned}
\end{equation}
{The derivation of \eqref{eq:joint-belief-update} is
provided in Appendix A, where the
temporal posterior decomposition and the observed
MPC counts are detailed. The sensing positions
$\mathbf u_{0:n}$ are treated as known design variables
determined by the preceding sensing decisions.}

The joint distribution in \eqref{eq:joint-belief-update}
combines the source-count statistics of the three MPC types
with their source--mode associations and the incorporation
of newly detected reflectors into the map. Conditional on
the complete physical reflector states, we assume independent
specular Bernoulli counts, diffuse Poisson counts, and Poisson
clutter counts. Let
$\kappa_t^{(j)}(\boldsymbol z;\mathbf u_t)$ denote the clutter
intensity, whose integral gives the mean clutter count
$\mu_{\mathrm{fa},t}^{(j)}(\mathbf u_t)
=\int\kappa_t^{(j)}(\boldsymbol z;\mathbf u_t)\,
\mathrm d\boldsymbol z$.
The number of specular assignments to reflector $k$ is
given by
$d_{k,t}^{(j)}(\boldsymbol a_t^{(j)})
=\sum_{l=1}^{L_t^{(j)}}\mathbf1\{a_{l,t}^{(j)}=(k,\mathrm{sp})\}$.
We introduce two indicators to enforce valid
new-reflector labeling and specular associations.
The new-reflector labeling indicator is
$\chi_{\mathrm{reg},t}
(\overline{\boldsymbol r}_t,\boldsymbol a_t;
\underline K_t,\boldsymbol L_t)
=\chi_{\mathrm{can},t}
(\boldsymbol a_t;\underline K_t,\boldsymbol L_t)
\allowbreak\prod_{s=1}^{M_t}
\mathbf1\left\{
\overline r_{s,t}
=\mathbf1\left[
b_{l_{t,s},t}^{(j_{t,s})}=k_{t,s}
\right]\right\}$,
and the specular-uniqueness indicator is
$\chi_{\mathrm{sp},t}(\boldsymbol a_t;K_t,\boldsymbol L_t)
=\prod_{j=1}^{J}\prod_{k=1}^{K_t}
\mathbf1\{d_{k,t}^{(j)}(\boldsymbol a_t^{(j)})\le1\}$.
Here, $\overline{\boldsymbol r}_t
=(\overline r_{1,t},\ldots,\overline r_{M_t,t})$,
and $\chi_{\mathrm{can},t}$ enforces the source--mode
domains defined in Subsection~\ref{subsec:state-association},
with its explicit form given below.
 Marginalizing the never-detected population and
applying the canonical labeling rule yields
\refstepcounter{equation}

Here,
$\boldsymbol y_t=(\underline{\boldsymbol y}_t,
\overline{\boldsymbol y}_t)$ and
$\overline{\boldsymbol\upsilon}_{s,t}
=(\overline{\boldsymbol\vartheta}_{s,t},
\overline{\boldsymbol\omega}_{s,t})$.
{The first-detection mean $\mu_{\mathrm N,t}(\mathbf u_{0:t})$, the expected number of newly detected reflectors, is defined in Appendix~\ref{app:ppp-marginalization}, Eq.~\eqref{eq:supp-first-detection-mean}.}
Each occupied new-reflector slot contributes its
corresponding {Poisson point process (PPP)} intensity, while an unoccupied slot
contributes a normalized auxiliary density. The
per-BS terms combine the clutter and diffuse count
statistics with specular occurrence and missed-detection
probabilities. The factorial terms account for the
exchangeable ordering of MPCs. The exponential factor
results from marginalizing the remaining PPP reflectors
that generate no MPC at the current epoch, yielding
the Poisson normalization for first-detected reflectors.
{The complete derivation of
\eqref{eq:canonical-new-state-count-joint}, including
the source-count distribution, canonical labeling, and
PPP marginalization, is provided in Appendix B.}

For a valid source--mode configuration, the MPC parameters
are conditionally independent given their associated sources.
When $\dim(\boldsymbol z_t^{(j)})=3L_t^{(j)}$ for every BS,
the conditional parameter density is obtained by combining
the corresponding single-MPC densities, yielding
\begingroup
\thinmuskip=1mu
\thickmuskip=2mu
\begin{equation}
\label{eq:epoch-parameter-density-expanded}
\begin{aligned}
&f(\boldsymbol z_t\mid\boldsymbol y_t,\boldsymbol a_t,
 \boldsymbol L_t;\mathbf u_t)
\\ &=\prod_{j=1}^{J}
 \prod_{\substack{1\le l\le L_t^{(j)}\\b_{l,t}^{(j)}=0}}
 \tfrac{\kappa_t^{(j)}(\boldsymbol z_{t,l}^{(j)};\mathbf u_t)}
 {\mu_{\mathrm{fa},t}^{(j)}(\mathbf u_t)}
 \\ &\quad\times\prod_{k=1}^{K_t}
 \prod_{\substack{1\le l\le L_t^{(j)}\\a_{l,t}^{(j)}=(k,\mathrm{sp})}}
 f_{\mathrm{sp},k,t}^{(j)}
 (\boldsymbol z_{t,l}^{(j)}\mid\boldsymbol\vartheta_{k,t};\mathbf u_t)
 \\ &\quad\times\prod_{k=1}^{K_t}
 \prod_{\substack{1\le l\le L_t^{(j)}\\a_{l,t}^{(j)}=(k,\mathrm{df})}}
 \tfrac{\lambda_{k,t}^{\mathrm{df},(j)}
 (\boldsymbol z_{t,l}^{(j)}\mid\boldsymbol y_{k,t};\mathbf u_t)}
 {\mu_{k,t}^{\mathrm{df},(j)}(\boldsymbol y_{k,t};\mathbf u_t)}.
\end{aligned}
\end{equation}

\endgroup

\noindent\unskip Substituting \eqref{eq:canonical-new-state-count-joint}
and \eqref{eq:epoch-parameter-density-expanded} into
\eqref{eq:joint-belief-update} combines the MPC
occurrence and parameter likelihoods. Using the clutter
intensity as a common reference, the clutter and diffuse
count rates combine with their corresponding parameter
densities. Grouping the resulting terms by reflector
and MPC yields the factorization
\begin{figure*}[!b]
\normalsize
\hrule height 0.4pt\relax
\begin{equation}
\label{eq:final-epoch-factorization}
\begingroup
\setlength{\jot}{4pt}
\begin{aligned}
f(\boldsymbol y_{0:n},\boldsymbol a_{1:n},\boldsymbol L_{1:n}
 \mid\boldsymbol z_{1:n};\mathbf u_{0:n})
&\quad\propto
 \underbrace{f(\boldsymbol y_0)}_{\text{initial joint prior}}
 \prod_{t=1}^{n}\Bigg\{
 \underbrace{C_t^{\mathrm{all}}
   (\boldsymbol z_t,\boldsymbol L_t;\mathbf u_{0:t})}
 _{\substack{\text{common count}\\\text{and clutter terms}}}
 \underbrace{\chi_{\mathrm{can},t}
   (\boldsymbol a_t;\underline K_t,\boldsymbol L_t)}
 _{\substack{\text{canonical association}\\\text{constraints}}}\\
&\hspace{1.5em}\times\prod_{k=1}^{\underline K_t}\Bigg[
 \underbrace{\underline q_{k,t}
   (\underline{\boldsymbol y}_{k,t}\mid\boldsymbol y_{k,t-1};\mathbf u_t)}
 _{\substack{\text{legacy-state transition}\\
\text{and diffuse count normalization}}}
 \underbrace{\prod_{j=1}^{J}\prod_{l=1}^{L_t^{(j)}}
   h_{k,l,t}^{(j)}(\underline{\boldsymbol y}_{k,t},a_{l,t}^{(j)};
     \boldsymbol z_{t,l}^{(j)},\mathbf u_t)}
 _{\text{likelihood factors for legacy reflectors}}\Bigg]\\
&\hspace{1.5em}\times\prod_{s=1}^{M_t}\Bigg[
 \underbrace{\overline q_{s,t}
   (\overline{\boldsymbol y}_{s,t};\mathbf u_{0:t})}
 _{\substack{\text{new-slot prior}\\\text{and diffuse count term}}}
 \underbrace{g_{s,t}
   (\overline{\boldsymbol y}_{s,t},a_{l_{t,s},t}^{(j_{t,s})};
     \boldsymbol z_{t,l_{t,s}}^{(j_{t,s})},\mathbf u_t)}
 _{\substack{\text{initiating likelihood factor for new reflectors}}}\\
&\hspace{1.5em}\times
 \underbrace{\prod_{j=1}^{J}
   \prod_{\substack{1\le l\le L_t^{(j)}\\\iota_t(j,l)>s}}
   h_{k_{t,s},l,t}^{(j)}(\overline{\boldsymbol y}_{s,t},a_{l,t}^{(j)};
     \boldsymbol z_{t,l}^{(j)},\mathbf u_t)}
 _{\text{additional likelihood factors for new reflectors}}\Bigg]
 \times\underbrace{\prod_{j=1}^{J}\prod_{k=1}^{K_t}
   \psi_{k,t}^{\mathrm{sp},(j)}
   (\boldsymbol y_{k,t},\boldsymbol a_t^{(j)};\mathbf u_t)}
 _{\substack{\text{specular missed detection}\\\text{and at-most-one constraint}}}
 \Bigg\}.
\end{aligned}
\endgroup
\end{equation}
\hrule height 0.4pt\relax
\end{figure*}
Here, $\boldsymbol y_{k,t}=\underline{\boldsymbol y}_{k,t}$
for legacy slots and
$\boldsymbol y_{k_{t,s},t}=\overline{\boldsymbol y}_{s,t}$
for new slots. The indices $k_{t,s}$ and $\iota_t(j,l)$
are determined by the slot and count definitions in
Subsection~\ref{subsec:state-association}.
The legacy-state factor is
$\underline q_{k,t}(\underline{\boldsymbol y}_{k,t}
\mid\boldsymbol y_{k,t-1};\mathbf u_t)
=f_{\mathrm{tr},k,t}(\underline{\boldsymbol y}_{k,t}
\mid\boldsymbol y_{k,t-1})
\exp[-\sum_{j=1}^{J}
\mu_{k,t}^{\mathrm{df},(j)}
(\underline{\boldsymbol y}_{k,t};\mathbf u_t)]$.
For a present new slot ($\overline r_{s,t}=1$), the
new-slot factor is
$\overline q_{s,t}(\overline{\boldsymbol y}_{s,t};
\mathbf u_{0:t})
=\beta_t(\overline{\boldsymbol\upsilon}_{s,t};
\mathbf u_{0:t-1})
\exp[-\sum_{j=1}^{J}
\mu_{k_{t,s},t}^{\mathrm{df},(j)}
(\overline{\boldsymbol y}_{s,t};\mathbf u_t)]$,
whereas for an absent slot ($\overline r_{s,t}=0$),
it is $f_{\mathrm d,k_{t,s}}
(\overline{\boldsymbol\upsilon}_{s,t})$.
These factors collect the diffuse Poisson count
exponentials, with the legacy-state factor additionally
incorporating the state transition and the new-slot
factor incorporating the PPP intensity or auxiliary
density. Neither contains a single-MPC parameter likelihood.
The local matching factor $h_{k,l,t}^{(j)}$ combines
the source occurrence and parameter likelihood of an
individual MPC, normalized by the clutter intensity.
It equals one when MPC $l$ is assigned to a source
other than reflector $k$, and zero when it is assigned
to an absent reflector. For an assignment to a present
reflector, its specular branch is
$p_{k,t}^{\mathrm{sp},(j)}
f_{\mathrm{sp},k,t}^{(j)}/\kappa_t^{(j)}$,
whereas its diffuse branch is
$\lambda_{k,t}^{\mathrm{df},(j)}/\kappa_t^{(j)}$.
The clutter intensity is evaluated at the corresponding
MPC parameter, and all reflector-dependent quantities
are evaluated at the associated state and sensing position.
For a specular branch with zero occurrence probability,
the occurrence--density product is defined directly as
zero, without evaluating an undefined conditional density.
The ratio representation requires positive clutter
intensity at the observed MPC parameters. When this
condition does not hold, the undivided product of
\eqref{eq:canonical-new-state-count-joint} and
\eqref{eq:epoch-parameter-density-expanded} is used,
with zero-probability source configurations contributing
zero.
The initiating factor $g_{s,t}$ combines the matching
contribution of the initiating MPC with the existence
state of new slot $s$. For a present slot, it equals
the local matching factor for reflector $k_{t,s}$ when
the initiating MPC is assigned to that reflector.
For an absent slot, it equals one when the initiating
MPC is assigned to another source. All other
configurations have zero contribution. The initiating
MPC is included in $g_{s,t}$ exactly once; consequently,
the additional matching factors for this slot involve
only MPCs whose global indices are strictly greater
than $s$.
The specular factor
$\psi_{k,t}^{\mathrm{sp},(j)}
(\boldsymbol y_{k,t},\boldsymbol a_t^{(j)};\mathbf u_t)$
accounts for missed specular detections and enforces
the at-most-one specular MPC constraint. It equals
$1-p_{k,t}^{\mathrm{sp},(j)}
(\boldsymbol y_{k,t};\mathbf u_t)$ when
$d_{k,t}^{(j)}(\boldsymbol a_t^{(j)})=0$, one when
$d_{k,t}^{(j)}(\boldsymbol a_t^{(j)})=1$, and zero
when $d_{k,t}^{(j)}(\boldsymbol a_t^{(j)})\geq2$.
The canonical source domains are imposed through
$\chi_{\mathrm{can},t}
(\boldsymbol a_t;\underline K_t,\boldsymbol L_t)
=\prod_{j=1}^{J}\prod_{l=1}^{L_t^{(j)}}
\chi_{l,t}^{(j)}
(a_{l,t}^{(j)};\underline K_t,\boldsymbol L_t)$.
The local indicator
$\chi_{l,t}^{(j)}
(a_{l,t}^{(j)};\underline K_t,\boldsymbol L_t)$
equals one for clutter assignments $(0,0)$ or for
reflector assignments satisfying
$1\leq b_{l,t}^{(j)}
\leq\underline K_t+\iota_t(j,l)$ and
$\zeta_{l,t}^{(j)}\in\{\mathrm{sp},\mathrm{df}\}$;
it equals zero otherwise.
Finally, the common multiplier is
$C_t^{\mathrm{all}}
(\boldsymbol z_t,\boldsymbol L_t;\mathbf u_{0:t})
=\exp[-\mu_{\mathrm N,t}(\mathbf u_{0:t})]
\prod_{j=1}^{J}\left[
\frac{\exp[-\mu_{\mathrm{fa},t}^{(j)}(\mathbf u_t)]}
{L_t^{(j)}!}
\prod_{l=1}^{L_t^{(j)}}
\kappa_t^{(j)}(\boldsymbol z_{t,l}^{(j)};\mathbf u_t)
\right]$.
For fixed observations and sensing
positions, this multiplier is independent of the reflector
states and association variables and can therefore be
absorbed into the posterior normalization. It is retained
in the factorization to preserve the corresponding
predictive observation likelihood.
{The detailed derivation of the factorization, including
the construction of the local matching factors, the
initiating factors for new reflectors, and the extraction
of the common multiplier, is provided in Appendix C.}
All BS-specific factors act on shared reflector-state
variables, thereby coupling geometry, existence, RF support,
and source assignments across BSs. Figure
\ref{fig:multibs-factor-graph} illustrates the resulting
factor-graph structure for one sensing epoch.
\begin{figure*}[!t]
\centering
\includegraphics[width=\linewidth]{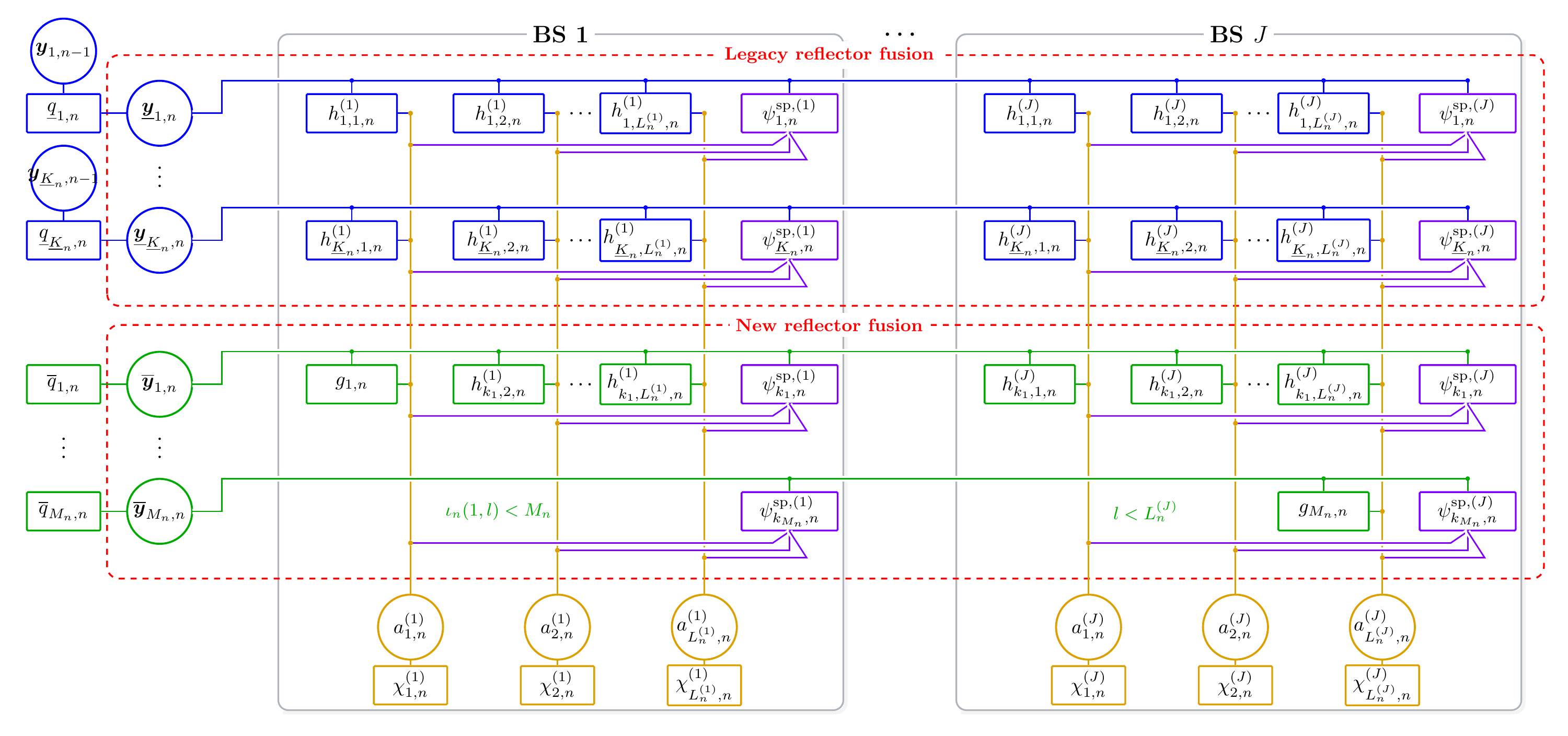}
\caption{{Hierarchical factor graph of the full-state multi-BS model.
The graph shows shared legacy and potential new-reflector states
across BSs, together with their transition, count, association,
and MPC likelihood factors. New reflectors are linked to their
initiating MPCs through $g$ factors and to subsequent MPCs through
$h$ factors. The magenta connections highlight RF-support variables.
Circles denote variables and rectangles denote factors; crossings
without junctions are not connections.}}
\label{fig:multibs-factor-graph}
\end{figure*}
The current map posterior is obtained by marginalizing
the full trajectory posterior:
\[
\begin{aligned}
&f(\boldsymbol y_n\mid\mathcal Z_{1:n};\mathbf u_{0:n})
\\ &=\sum_{\boldsymbol a_{1:n}}\int
f(\boldsymbol y_{0:n},\boldsymbol a_{1:n}
\mid\mathcal Z_{1:n};\mathbf u_{0:n})
\,\mathrm d\boldsymbol y_{0:n-1}.
\end{aligned}
\]
It provides reflector existence probabilities,
joint geometry--support beliefs, and cell-wise
RF-support marginals.

\subsection{Online Support and Reflector Management}
\label{subsec:active-support}
As illustrated in Fig. 1(a), environment reconstruction proceeds incrementally as the UAV acquires MPC observations along its trajectory. The joint Bayesian model established above provides the full-state reference for map inference. To support online reconstruction as the sensing region evolves, we introduce an online management scheme that adapts the computational state while maintaining the probabilistic map representation.

Online inference jointly maintains reflector existence, geometry, and active RF-support cells. Archived support cells retain their stored support probabilities, whereas unknown cells preserve their implicit reference priors until they become relevant to acquired MPC observations. Relevant unknown cells are instantiated through normalized prior extension, and archived cells are reactivated using their stored beliefs. Reflectors outside the relevant sensing region are archived with persistent identities and retrieved for subsequent map updates or candidate observation prediction. Reactivation restores an existing legacy hypothesis, preserving its geometry and support information. The current MPC likelihood is incorporated once in each update.

The archived and unknown support cells form the frozen-support set, which is marginalized jointly across BSs under its stored Bernoulli representation. The Poisson count exponentials and cellwise specular factors admit analytical reduction, while a subset recursion evaluates the remaining diffuse contributions. The resulting marginalized factors support both online inference and candidate observation prediction. {The complete online management procedure and its mathematical details are provided in Appendix D.}

\section{Support-Aware Active Waypoint Planning}
\label{sec:active-planning}
{The Bayesian reconstruction framework in Sec.~\ref{sec:rf-support}
provides a probabilistic representation of PES through reflector existence,
geometry, and local RF support. Reflector existence
and geometry identify the physical surfaces and their
spatial locations, while the RF-support posterior
characterizes their local propagation functionality.
Building on this map, we predict future multi-BS MPC
observations at candidate UAV positions and evaluate
their expected information gain under the online
support representation. The resulting information
gain is combined with exploration utility and flight
cost to guide closed-loop waypoint selection.}

\subsection{Expected Information Gain from MPC Observations}
\label{subsec:joint-belief-prediction}
\label{subsec:joint-EIG}
{
At a candidate UAV position $\mathbf u$, let
$\boldsymbol L^+=(L^{+,(1)},\ldots,L^{+,(J)})$
denote the future MPC counts across the $J$ BSs, and
$\boldsymbol z^+=(\boldsymbol z^{+,(1)},\ldots,
\boldsymbol z^{+,(J)})$ collect their delay--angle
parameters. The expected information gain about the
current map is
\begin{equation}
\label{eq:eig-definition}
\begin{aligned}
\mathcal I_n(\mathbf u)
={}&I(\boldsymbol y_n;\boldsymbol z^+,\boldsymbol L^+
\mid\mathcal D_n;\mathbf u)\\
={}&\sum_{\boldsymbol L^+\in\mathbb N_0^J}
\int f(\boldsymbol y_n\mid\mathcal D_n)
f(\boldsymbol z^+,\boldsymbol L^+
\mid\boldsymbol y_n,\mathcal D_n;\mathbf u)\\
&\quad\times
\log\frac{
f(\boldsymbol z^+,\boldsymbol L^+
\mid\boldsymbol y_n,\mathcal D_n;\mathbf u)}
{f(\boldsymbol z^+,\boldsymbol L^+\mid\mathcal D_n;\mathbf u)}
\,\mathrm d\boldsymbol z^+\,\mathrm d\boldsymbol y_n,
\end{aligned}
\end{equation}
where $\mathcal D_n=(\mathcal Z_{1:n},\mathbf u_{0:n})$
and $\mathbb N_0=\{0,1,\ldots\}$.
For each count vector,
$\dim(\boldsymbol z^{+,(j)})=3L^{+,(j)}$.
Thus, the count summation includes empty observations,
allowing both detected MPCs and missed-detection
information to contribute to map refinement.}
{
The conditional future observation distribution combines the joint count–association model in Section~\ref{sec:rf-support} with the MPC parameter likelihood in Section~\ref{sec:framework}.
Under the static-reflector model, the current reflector
states $\boldsymbol y_n$ serve as the legacy states
at epoch $n+1$, while the remaining never-detected
reflector population is described by
$\beta_{n+1}(\boldsymbol\upsilon;\mathbf u_{0:n})$,
where $\boldsymbol\upsilon=(\boldsymbol\vartheta,
\boldsymbol\omega)$. For a future count vector,
let $M^+=\sum_{j=1}^{J}L^{+,(j)}$ denote the total
number of MPCs and let $\overline{\boldsymbol y}_{n+1}$
collect the corresponding potential new-reflector slots.
Marginalizing their states and the future source--mode
associations $\boldsymbol a^+$ yields
\begin{equation}
\label{eq:registered-target-likelihood}
\begin{aligned}
&f(\boldsymbol z^+,\boldsymbol L^+
\mid\boldsymbol y_n,\mathcal D_n;\mathbf u)\\
&=\sum_{\boldsymbol a^+}\int
f(\overline{\boldsymbol y}_{n+1},\boldsymbol a^+,
\boldsymbol L^+\mid\boldsymbol y_n;
\mathbf u,\beta_{n+1})\\
&\qquad\times
f(\boldsymbol z^+\mid\boldsymbol y_n,
\overline{\boldsymbol y}_{n+1},\boldsymbol a^+,
\boldsymbol L^+;\mathbf u)
\,\mathrm d\overline{\boldsymbol y}_{n+1}.
\end{aligned}
\end{equation}
The first factor follows the joint count--association
model in \eqref{eq:canonical-new-state-count-joint},
including the PPP contribution of newly detected
reflectors; the second follows the conditional MPC
parameter model in
\eqref{eq:epoch-parameter-density-expanded}.
All BSs share the same reflector states before
marginalization, preserving their joint observation
dependence. Averaging the conditional observation
distribution over the current-map posterior gives
the predictive density in the denominator of
\eqref{eq:eig-definition}:
$f(\boldsymbol z^+,\boldsymbol L^+\mid\mathcal D_n;\mathbf u)
=\int f(\boldsymbol z^+,\boldsymbol L^+
\mid\boldsymbol y_n,\mathcal D_n;\mathbf u)
f(\boldsymbol y_n\mid\mathcal D_n)
\,\mathrm d\boldsymbol y_n$.}
{
The resulting criterion jointly values reflector
confirmation, geometric refinement, and RF-support
learning through future MPC counts and parameters.
The undetected reflector population contributes to
future observation prediction, while the information
target remains the current map. {For online planning, the full-state information objective
is evaluated under the active-support representation
introduced in Subsection~\ref{subsec:active-support},
where frozen support is marginalized using its stored
probability distribution. The resulting support-aware
information criterion is detailed in
Appendix~E.}}

\subsection{Exploration, Flight Cost, and Closed-Loop Execution}
\label{subsec:waypoint-execution}

At each sensing epoch, candidate viewpoints are generated
from local observation directions, frontiers of the known
safe region, and viewpoints of estimated RF-supported
regions. The feasible set $\mathcal W_n^{\mathrm{feas}}$
retains candidates satisfying the sensing and motion
constraints, with a safe connecting path from the current
UAV position $\mathbf u_n$ and sufficient remaining
flight budget.
For each feasible candidate, the exploration utility
$\mathcal V_{\mathrm{exp},n}(\mathbf u)$ favors viewpoints
in insufficiently explored regions, complementing the
information gain obtained from the predicted MPC
observations. The flight cost
$\mathcal C_{\mathrm{fly},n}(\mathbf u)$ is evaluated
along the feasible path connecting $\mathbf u_n$ to
the candidate, accounting for the travel required to
reach the next sensing position. The two terms follow
the utility formulation in \eqref{eq:waypoint-utility},
with the support-aware information gain
$\mathcal I_n^{\mathrm{act}}(\mathbf u)$ derived in
Appendix~E.
Only the selected next waypoint is executed. Upon
arrival, the UAV acquires new multi-BS MPC observations,
which update the map posterior and the remaining
never-detected reflector intensity. The online support
and reflector management in Subsection~\ref{subsec:active-support}
then updates the active map representation for the next
planning cycle, completing the closed-loop reconstruction.

\setlength{\textfloatsep}{10pt plus 2pt minus 2pt}
\setlength{\intextsep}{10pt plus 2pt minus 2pt}
\section{Numerical Results and Analysis}
In this section, we evaluate MAPER through numerical
simulations. We first describe the simulation scenario
and benchmark configurations. We then examine the effects
of sensing-position selection and map representation on
reconstruction accuracy, target-facade recall, and flight
efficiency, using the reconstructed maps and executed
trajectories to interpret the results. Finally, we evaluate
the communication utility of the reconstructed maps for
beam management over  predefined UAV trajectories in two regions with complementary
propagation conditions.
\label{sec:simulation}
\begin{figure*}[!htb]
  \centering

  \begin{minipage}[b]{0.365\textwidth}
    \centering
    \subfloat[]{\parbox[c][54mm][c]{\linewidth}{\centering\includegraphics[width=\linewidth]{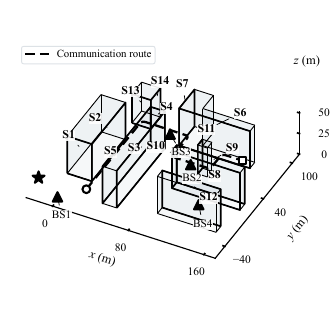}}}
  \end{minipage}\hfill
  \begin{minipage}[b]{0.296\textwidth}
    \centering
    \subfloat[]{\parbox[c][54mm][c]{\linewidth}{\centering\includegraphics[width=\linewidth]{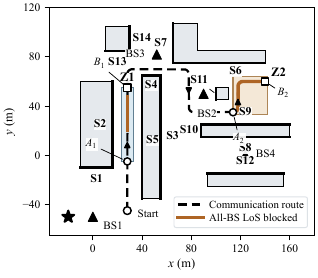}}}
  \end{minipage}\hfill
  \begin{minipage}[b]{0.322\textwidth}
    \centering
    \subfloat[]{%
      \begin{minipage}[c][54mm][c]{\linewidth}
        \centering
        \includegraphics[width=\linewidth]{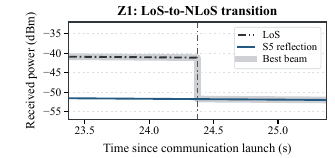}
        \par\vspace{-0.8mm}
        \includegraphics[width=\linewidth]{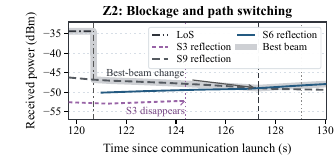}
      \end{minipage}}%
  \end{minipage}
  \caption{Simulation scene and representative propagation paths along a reference communication route. (a), (b) Three-dimensional and top views. Triangles denote BSs;
  the star marks the mapping UAV's start. Bold facade labels S1--S14
  identify the reconstruction targets. Markers $A_i$, $B_i$ delimit Z$i$;
  orange route segments in (b) have no LoS connection to any BS.
  (c) Path powers under each path's best codeword and full-channel
  best-beam power (gray) in Z1 (top) and Z2 (bottom).
  Dash-dotted lines mark LoS loss. In Z2, the purple dotted, black dashed,
  and gray dotted lines mark S3 disappearance, the best-beam change,
  and S6's sustained 1~dB advantage over S9, respectively.}
\label{fig:scenario-communication}
\end{figure*}

\subsection{Experimental Setup}
\label{subsec:simulation-setup}

We consider the seven-building urban scene shown in
Figure~\ref{fig:scenario-communication}(a) and (b),
with building geometry specified in
Table~\ref{tab:building-geometry}.
Four BSs are deployed at $(0,-50,4)$, $(90,50,4)$,
$(52,82,4)$, and $(124,0,4)$~m, respectively.
The 14 building facades visible to at least one BS
are labeled S1--S14 and serve as the reconstruction
targets.
The mapping UAV departs from $(-20,-50,20)$~m and
explores the region
$[-40,220]\times[-60,120]\times[6,28]$~m under a
900~m flight budget. The travel distance between
consecutive sensing positions is limited to 6~m.
All configurations use a 9~m sensing range for
flight-safety assessment.
\begin{figure*}[!t]
  \centering
  \includegraphics[width=\textwidth]{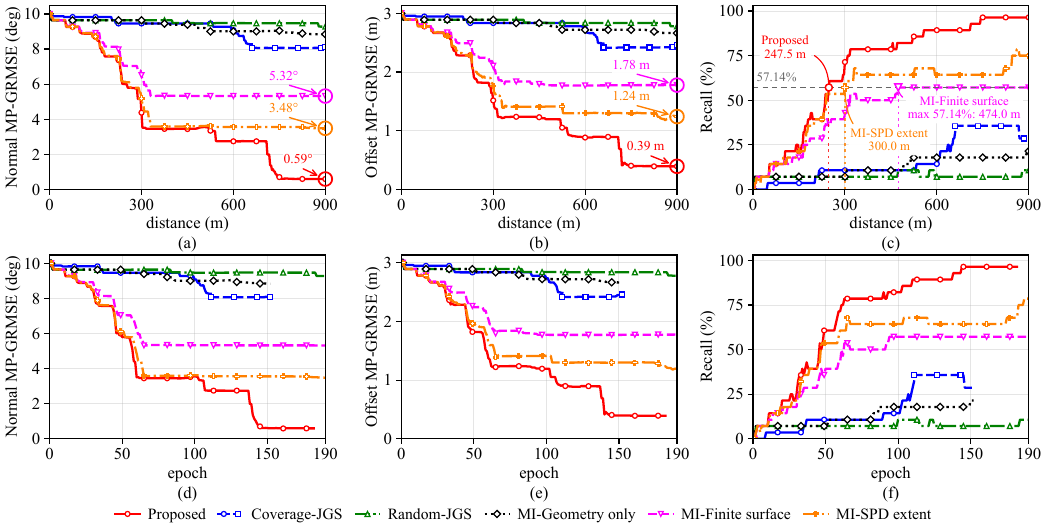}
  \caption{Reconstruction performance versus flight distance
  in (a)--(c) and sensing epoch in (d)--(f).}
  \label{fig:reconstruction-performance}
\end{figure*}

At each sensing epoch, we use Sionna Ray Tracing
(v1.2.1) to simulate propagation paths from the UAV
at its current position to all four BSs.
The solver uses a maximum path depth of one,
including line-of-sight propagation, specular
reflection, and diffuse scattering, while excluding diffraction and transmission.
It uses 80,000 samples per source and a maximum of
100,000 paths per source.
Building surfaces follow the ITU concrete material
model~\cite{itu2023p2040}, with the material thickness
and scattering coefficient set to 0.2~m and 0.3,
respectively.
The UAV transmits at 23~dBm over a 100~MHz bandwidth
centered at 28~GHz. The link budget includes the
transmit and receive array gains corresponding to
a $4\times4$ UAV array and an $8\times8$ BS array,
respectively, together with a receiver noise figure
of 7~dB. At each sensing position, the UAV sweeps
120 transmit beams over 15~ms, while all BSs receive
the sounding signals concurrently.
The measurement front end merges paths within
delay--angle resolution cells of 10~ns and $3^\circ$.
Measurement errors and clutter account for imperfect
parameter estimation and spurious detections,
following~\cite{liu2026fusion}.
Gaussian measurement errors have nominal standard
deviations of 0.18~m, $1.2^\circ$, and $1.0^\circ$
for path length, azimuth, and elevation, respectively.
Clutter counts follow a Poisson distribution with
mean 0.04 per BS per epoch.
\begin{table*}[!htb]
  \centering\footnotesize
  \caption{Building geometry. Horizontal centers $(x,y)$ and
  dimensions $(L_x,L_y,H)$ are given in meters. All buildings
  extend upward from $z=0$. The two arms form a single L-shaped
  building, with no reflecting interface between them.}
  \label{tab:building-geometry}
  \setlength{\tabcolsep}{4pt}
  \begin{tabular}{@{}lcc@{\hspace{6mm}}lcc@{}}
    \toprule
    Building & Center & Dimensions & Building & Center & Dimensions \\
    \midrule
    West & $(3,25)$ & $(26,70,45)$
      & East, middle & $(124,20)$ & $(72,10,45)$ \\
    Central & $(47.5,15)$ & $(15,100,45)$
      & East, north & $(105,50)$ & $(10,9.6,35)$ \\
    L, horizontal arm & $(102.5,80)$ & $(75,10,45)$
      & East, south & $(124,-20)$ & $(62,10,45)$ \\
    L, vertical arm & $(75,96)$ & $(20,22,45)$
      & Northwest & $(20,95)$ & $(20,20,35)$ \\
    \bottomrule
  \end{tabular}
\end{table*}
The joint geometry--support mapper (JGS) in MAPER
uses 3~m support cells and 0.5~m integration panels.
{{
The implementation uses four active support cells per
reflector as a computational budget, yielding at most
$2^4=16$ joint binary configurations.
The active set is reselected after acquiring the current
MPCs and before the Bayesian update.
Selection prioritizes cells consistent with interaction
points inferred from the current MPCs, followed by cells
with high predicted observation exposure or meeting
reactivation criteria.
Remaining candidates are ranked by exposure weighted by
binary-support entropy.
Here, exposure measures the potential detectable MPC count
with local RF support set to one.
The selected cell identities remain fixed during the update
and subsequent waypoint evaluation.
Cells leaving the active set retain their marginal support
probabilities for later reactivation, allowing the stored
support map to extend beyond the four jointly updated cells.
}}
Six configurations are compared to examine the
effects of sensing-position selection and spatial
map representation.
\emph{MAPER} (labeled Proposed in the plots) combines
JGS with information-based waypoint selection
and exploration.
To compare sensing policies with the same mapper,
\emph{Coverage-JGS} prioritizes candidates that
extend sensing coverage to previously unobserved
space without evaluating MPC-based information gain,
whereas \emph{Random-JGS} randomly selects positions
from the feasible candidate set.
To assess the effect of map representation under
MI-based waypoint selection, we construct three
additional baselines.
\emph{MI-Geometry only} retains reflecting-plane
geometry encoded by VAs~\cite{leitinger2019slam},
without finite-extent constraints.
With reference to~\cite{chu2022joint},
\emph{MI-Finite surface} estimates each reflector's
finite extent as the convex hull of recovered interaction
points projected onto the estimated reflector plane.
With reference to~\cite{zhai2025extended,ge2025beyond},
\emph{MI-SPD extent} represents each reflector's
extent using an elliptical model parameterized by
a symmetric positive-definite shape matrix.
The latter two baselines adapt the cited
spatial-representation principles to the considered
multi-BS setting.
They share MAPER's ray-tracing and measurement
settings, reflector-geometry update procedure,
and initialization, including the BS and UAV
configurations, reflector hypotheses, and available
initial map information.
Their respective extent representations are
incorporated into map updating and observation
prediction.
For evaluation, estimated planes are matched
one-to-one to the target facades using their
associated MPC evidence, requiring a target-attribution
fraction of at least 0.5.
For $\ell\in\{\mathrm{normal},\mathrm{offset}\}$,
the miss-penalized geometric root-mean-square error
(MP-GRMSE) is
$M_{\ell,n}=\bigl[\tfrac{1}{N_{\mathrm T}}\bigl(\sum_{i\in\mathcal A_n}\min\{e_{\ell,i},c_\ell\}^{2}+(N_{\mathrm T}-|\mathcal A_n|)c_\ell^{2}\bigr)\bigr]^{1/2}$,
where $N_{\mathrm T}$ is the total number of target
facades,
$\mathcal A_n$ is the set of matched target facades
at epoch $n$, and $e_{\ell,i}$ is the corresponding
geometric error for target $i$.
The cutoffs are $c_{\mathrm{normal}}=10^\circ$ and
$c_{\mathrm{offset}}=3$~m.
Normal error is the angle between sign-aligned plane
normals, and offset error is computed using the same
sign alignment.
Matched-target errors are clipped at the corresponding
cutoffs, while each unmatched target incurs the
cutoff penalty.
Thresholded recall is the fraction of the
$N_{\mathrm T}$ target facades whose matched estimates
satisfy both $e_{\mathrm{normal}}\leq3^\circ$ and
$e_{\mathrm{offset}}\leq1$~m.

\begin{figure*}[!t]
  \centering
  \includegraphics[width=\textwidth]{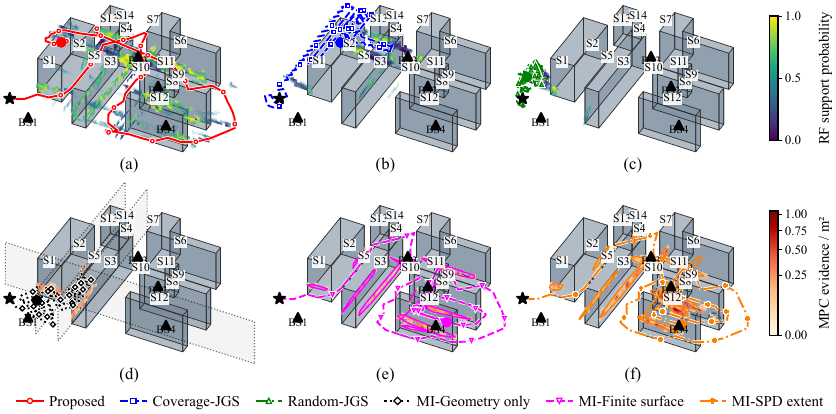}
  \caption{{Reconstructed maps and executed trajectories at a flight distance of 900 m from a representative simulation run. (a)–(c) MAPER, Coverage-JGS, and Random-JGS, respectively, with colors indicating RF-support probabilities. (d)–(f) MI-Geometry only, MI-Finite surface, and MI-SPD extent, respectively, with colors indicating associated MPC evidence per unit area. The two rows use different color scales and represent distinct map quantities. Gray buildings and labels S1–S14 provide the scene reference, while polygon and ellipse outlines indicate the estimated finite extents.}}
  \label{fig:reconstruction-maps}
\end{figure*}

\subsection{Reconstruction Performance and Flight Efficiency}
\label{subsec:reconstruction-results}

Figure~\ref{fig:reconstruction-performance} compares
the six configurations in terms of normal and offset
MP-GRMSE and thresholded recall. The distance-based
results in (a)--(c) assess reconstruction under a limited
flight budget, while the epoch-based results in (d)--(f)
show progress with successive sensing epochs.
Among the configurations sharing the JGS mapper, MAPER
achieves substantially lower MP-GRMSE and higher recall
than Coverage-JGS and Random-JGS after the initial
exploration phase. Coverage-JGS improves upon Random-JGS
but remains less effective than MAPER. This comparison
highlights the benefit of information-guided sensing
over coverage expansion and random sampling in the
evaluated scene, even when the mapper is unchanged.
Under MI-based waypoint selection, both MI-Finite surface
and MI-SPD extent outperform MI-Geometry only, while
MI-SPD extent further improves upon MI-Finite surface
during the later stages of the mission. Both finite-extent
baselines eventually show limited additional gains,
whereas MAPER continues to reduce MP-GRMSE and increase
recall. At 900~m, MAPER achieves normal and offset
MP-GRMSE of $0.59^\circ$ and 0.39~m, respectively,
compared with $5.32^\circ$ and 1.78~m for MI-Finite
surface. Their average thresholded recalls are 96.4\%
and 57.1\%, respectively. These results support the
joint geometry--support mapper within the information-based
planning framework, with the comparison reflecting
the respective inference and representation capabilities
of the different mappers.
To compare flight efficiency at a common reconstruction
quality, we use the peak recall achieved by MI-Finite
surface within the 900~m budget as the reference,
under the $3^\circ$ normal and 1~m offset error thresholds.
This reference represents the best target-recovery
level attained by that baseline within the budget.
We compare the distances at which the averaged recall
curves first reach this level. MAPER requires 47.8\%
less flight distance than MI-Finite surface and 17.5\%
less than MI-SPD extent. The epoch-based curves show
a consistent advantage. At sensing epoch 150, MAPER
achieves normal and offset MP-GRMSE of $0.61^\circ$
and 0.40~m, respectively, indicating improved
reconstruction with respect to both flight expenditure
and the number of sensing epochs.
The complementary evaluation of false-positive
reflector counts and precision in Appendix~F further shows that MAPER maintains
a favorable balance between target recovery and
false-reflector suppression.

Figure~\ref{fig:reconstruction-maps} presents the
reconstructed maps and executed trajectories from
a representative simulation run at 900~m. MAPER
explores both sides of the street and the eastern
building group, retaining estimates for all 14 target
facades. In this run, Coverage-JGS, Random-JGS, and
MI-Geometry only retain 5, 2, and 3 targets, respectively,
while MI-Finite surface and MI-SPD extent retain
11 and 13 targets. These spatial results illustrate
differences in target recovery across the scene and
help explain the MP-GRMSE curves, which penalize
missing targets as well as geometric errors.

\subsection{Map-Assisted Communication}
\label{subsec:communication-results}
\begin{table*}[!t]
  \centering\small
  \caption{Average beam-management performance.
  Each entry reports the values for Z1/Z2.}
  \label{tab:communication-results}
  \setlength{\tabcolsep}{4pt}
  \begin{tabular}{@{}lccccc@{}}
    \toprule
    Method
    & $C_{\mathrm{1dB}}$ (\%)
    & P95 loss (dB)
    & $T_{>\mathrm{1dB}}$ (s)
    & Probed beams
    & Occupancy (\%) \\
    \midrule
    Tracking
    & 75.53/53.11
    & 11.90/3.83
    & 7.350/11.176
    & 12112 / 7776
    & 5.05 / 5.08 \\
    Tracking+backup
    & 99.60/94.63
    & 0.00/2.09
    & 0.140/1.316
    & 13008 / 8336
    & 5.42 / 5.44 \\
    BIM+tracking
    & 77.33/93.86
    & 11.82/1.47
    & 6.810/0.944
    & 12112 / 7776
    & 5.05 / 5.08 \\
    Map+tracking
    & 100.00/99.53
    & 0.00/0.11
    & 0.010/0.044
    & 12112 / 7776
    & 5.05 / 5.08 \\
    \bottomrule
  \end{tabular}
\end{table*}

We evaluate the communication utility of the reconstructed
maps in two regions with complementary propagation
conditions, as illustrated in Fig.~\ref{fig:scenario-communication}.
In Z1, the UAV moves from a line-of-sight region into a {non-line-of-sight}-only
region, requiring a transition to an available reflected
path when the direct path becomes blocked. In Z2, communication
is dominated by NLoS propagation, where changes in reflector
visibility and received powers affect the availability
and relative strength of reflected paths.
For each region, we use 10 fixed UAV test trajectories,
giving 20 trajectories in total. All trajectories are
flown at 2~m/s, with each maintaining a constant altitude
of 18, 20, or 22~m.
The Z1 trajectories are 60~m long and last 30~s,
whereas the Z2 trajectories have length
$38.28$~m and duration
$19.14$~s.
Their geometric definitions are fixed before method
evaluation. Z1 trajectories cross the geometric LoS
blockage boundary of BS1, while Z2 trajectories follow
translated routes with a smooth turn from northward
to eastward flight in the NLoS-dominated region of BS2.
We evaluate five independently reconstructed maps obtained using MAPER. For each test trajectory, two ray-tracing channel realizations with different random seeds are generated. All four beam-management methods are evaluated using the same test trajectories and channel realizations.
{Following the beam-index-map (BIM) concept~\cite{wu2024bim},
BIM+tracking obtains candidate directions from historical
beam-power measurements collected at the UAV acquisition
positions along the corresponding active reconstruction
trajectory. In contrast, Map+tracking uses MPC observations
from the same trajectory to infer reflector geometry and
{RF support}. Thus, the two methods exploit
spatial information collected along the same trajectory
in different forms: position-indexed beam-power
measurements for BIM and a propagation-oriented
probabilistic map for MAPER.}
All methods use the same 120-beam UAV transmit codebook
and an ordinary probing budget of $K=8$ beams per
20~ms management round. {Further implementation details
are provided in Appendix~G.}

We evaluate candidate coverage $C_{\mathrm{1dB}}$,
the time-weighted 95th percentile of active-beam loss,
the duration $T_{>1\mathrm{dB}}$ for which this loss
exceeds 1~dB, the number of probed beams, and the
actual probing occupancy. Candidate coverage measures
the fraction of serviceable ordinary decisions whose
candidate set contains a beam within 1~dB of the
full-codebook optimum. Actual probing occupancy includes
initial acquisition, ordinary probing, periodic
full-codebook sweeps, and recovery scans, excluding
control delay. {The detailed evaluation rules are given
in Appendix~G.}

Table~\ref{tab:communication-results} demonstrates the utility
of the reconstructed map for two complementary beam-management
tasks. In Z1, Map+tracking achieves 100.00\% candidate coverage, compared with 99.60\% for Tracking+backup, while requiring 6.89\% fewer probes. This demonstrates that reconstructed propagation directions can lower the probing cost for identifying an alternative beam.
In Z2, the map further supports selection between competing
NLoS paths that remain available. At the same probing occupancy,
Map+tracking reduces the average per-trajectory P95 active-beam
loss by 1.36~dB relative to BIM+tracking, reaching 0.11~dB.
Across both regions, average near-optimal candidate coverage
exceeds 99.5\% without increasing the ordinary probing budget.
These results show that the reconstructed map provides useful
beam candidates for both LoS-to-NLoS transitions and NLoS
path switching.
\section{Conclusion}
\label{sec:conclusion}
{We presented MAPER, a Bayesian framework for active
propagation environment reconstruction from UAV--BS
multipath observations. MAPER provides a probabilistic
representation of PES
by associating reflector existence and geometry with
cell-wise local RF-support states. Reflector existence
and geometry identify the physical surfaces and their
spatial locations, while the RF-support posterior
characterizes which local regions support RF interactions
and quantifies uncertainty in this functionality,
conditioned on reflector existence.
This joint inference connects map updating with future
MPC prediction and active waypoint selection. The
learned RF support helps identify surface regions
likely to contribute observable MPCs, allowing active
sampling to account for both map uncertainty and
measurement availability and guiding the selection
of reflected-path beam candidates. In the evaluated
urban scene, MAPER retains estimates for all target
facades within a 900~m flight budget. The communication
cases further show improved beam-candidate coverage
at a fixed probing budget, complementing measured
beam-power information.}

\FloatBarrier
\appendices
\numberwithin{equation}{section}
\renewcommand{\theequation}{\Alph{section}\arabic{equation}}
\renewcommand{\theHequation}{\Alph{section}.\arabic{equation}}
\setcounter{figure}{0}
\setcounter{table}{0}
\renewcommand{\thefigure}{S\arabic{figure}}
\renewcommand{\thetable}{S\arabic{table}}
\renewcommand{\theHfigure}{appendix.\arabic{figure}}
\renewcommand{\theHtable}{appendix.\arabic{table}}
\renewcommand{\thealgorithm}{D\arabic{algorithm}}
\section{Derivation of the Joint Posterior}
\label{app:trajectory-posterior}

For each epoch $t\leq n$, let
$\boldsymbol z_t=(\boldsymbol z_t^{(1)},\ldots,
\boldsymbol z_t^{(J)})$ denote the MPC parameter lists
and $\boldsymbol L_t=(L_t^{(1)},\ldots,L_t^{(J)})$
their corresponding lengths. The reflector state is
partitioned into legacy states
$\underline{\boldsymbol y}_t$ and potential
new-reflector states $\overline{\boldsymbol y}_t$,
as defined in Section~\ref{subsec:state-association} of the main text.
The initial map is described by the joint prior
$f(\boldsymbol y_0)$. The initially undetected
reflectors form an independent Poisson point process
(PPP) with intensity $\beta_1(\boldsymbol\upsilon)$,
where
$\boldsymbol\upsilon=(\boldsymbol\vartheta,
\boldsymbol\omega)$ parameterizes the geometry and
RF support of a present reflector. Before epoch $t$,
the remaining PPP intensity is
$\beta_t(\boldsymbol\upsilon;\mathbf u_{0:t-1})$,
which incorporates the probability of no MPC detection
at the preceding sensing positions. Its recursive
evolution is derived in Appendix C.

The joint prior of the reflector-state trajectory,
MPC associations, and observation counts follows
from the probability chain rule:
\begin{equation}
\begin{aligned}
&f(\boldsymbol y_{0:n},\boldsymbol a_{1:n},
\boldsymbol L_{1:n};\mathbf u_{0:n})
\\ &=
f(\boldsymbol y_0)
\prod_{t=1}^{n} f(\boldsymbol y_t,\boldsymbol a_t,\boldsymbol L_t
\mid\boldsymbol y_{0:t-1},
\boldsymbol a_{1:t-1},
\boldsymbol L_{1:t-1};\mathbf u_{0:n}).
\end{aligned}
\label{eq:supp-prior-chain-rule}
\end{equation}

At each epoch, partitioning the current reflector state
into its legacy and potential new-reflector components
gives
\begin{equation}
\begin{aligned}
&f(\boldsymbol y_t,\boldsymbol a_t,\boldsymbol L_t
\mid\boldsymbol y_{0:t-1},
\boldsymbol a_{1:t-1},\boldsymbol L_{1:t-1};
\mathbf u_{0:n})\\
&=
f(\underline{\boldsymbol y}_t
\mid\boldsymbol y_{0:t-1},
\boldsymbol a_{1:t-1},\boldsymbol L_{1:t-1};
\mathbf u_{0:n})
\\ &\quad\times f(\overline{\boldsymbol y}_t,\boldsymbol a_t,
\boldsymbol L_t
\mid\underline{\boldsymbol y}_t,
\boldsymbol y_{0:t-1},
\boldsymbol a_{1:t-1},\boldsymbol L_{1:t-1};
\mathbf u_{0:n}).
\end{aligned}
\label{eq:supp-state-splitting}
\end{equation}

The legacy reflector states follow the Markov
transition model:
\begin{equation}
\begin{aligned}
&f(\underline{\boldsymbol y}_t
\mid\boldsymbol y_{0:t-1},
\boldsymbol a_{1:t-1},\boldsymbol L_{1:t-1};
\mathbf u_{0:n})
\\ &=
f_{\mathrm{tr}}(
\underline{\boldsymbol y}_t
\mid\boldsymbol y_{t-1}).
\end{aligned}
\label{eq:supp-legacy-markov}
\end{equation}
The joint distribution of potential new-reflector
states, source--mode associations, and MPC counts
depends on the preceding sensing history through
the remaining PPP intensity $\beta_t$, and on the
current sensing position $\mathbf u_t$:
\begin{equation}
\begin{aligned}
&f(\overline{\boldsymbol y}_t,\boldsymbol a_t,
\boldsymbol L_t
\mid\underline{\boldsymbol y}_t,
\boldsymbol y_{0:t-1},
\boldsymbol a_{1:t-1},\boldsymbol L_{1:t-1};
\mathbf u_{0:n})
\\ &= f(\overline{\boldsymbol y}_t,\boldsymbol a_t,
\boldsymbol L_t
\mid\underline{\boldsymbol y}_t;
\mathbf u_t,\beta_t).
\end{aligned}
\label{eq:supp-current-generation-law}
\end{equation}

Substituting
\eqref{eq:supp-state-splitting}--\eqref{eq:supp-current-generation-law}
into \eqref{eq:supp-prior-chain-rule} yields
\begin{equation}
\begin{aligned}
&f(\boldsymbol y_{0:n},\boldsymbol a_{1:n},
\boldsymbol L_{1:n};\mathbf u_{0:n})
\\ &=
f(\boldsymbol y_0)
\prod_{t=1}^{n}
f_{\mathrm{tr}}(
\underline{\boldsymbol y}_t
\mid\boldsymbol y_{t-1})
\\ &\quad\times f(\overline{\boldsymbol y}_t,\boldsymbol a_t,
\boldsymbol L_t
\mid\underline{\boldsymbol y}_t;
\mathbf u_t,\beta_t).
\end{aligned}
\label{eq:supp-time-prior-decomposition}
\end{equation}

Conditional on the reflector states, source--mode
associations, observation counts, and sensing positions,
the MPC parameter likelihood factors across sensing
epochs:
\begin{equation}
\begin{aligned}
&f(\boldsymbol z_{1:n}
\mid\boldsymbol y_{0:n},\boldsymbol a_{1:n},
\boldsymbol L_{1:n};\mathbf u_{0:n})
\\ &=
\prod_{t=1}^{n} f(\boldsymbol z_t
\mid\boldsymbol y_t,\boldsymbol a_t,
\boldsymbol L_t;\mathbf u_t).
\end{aligned}
\label{eq:supp-parameter-time-decomposition}
\end{equation}
Applying Bayes' rule and substituting
\eqref{eq:supp-time-prior-decomposition} and
\eqref{eq:supp-parameter-time-decomposition}
gives the joint posterior:
{\begin{equation}
\begin{aligned}
&f(\boldsymbol y_{0:n},\boldsymbol a_{1:n},
\boldsymbol L_{1:n}
\mid\boldsymbol z_{1:n};\mathbf u_{0:n})
\\ &\propto f(\boldsymbol y_0)
\prod_{t=1}^{n}
f_{\mathrm{tr}}(
\underline{\boldsymbol y}_t
\mid\boldsymbol y_{t-1})
\\ &\quad\times f(\overline{\boldsymbol y}_t,\boldsymbol a_t,
\boldsymbol L_t
\mid\underline{\boldsymbol y}_t;
\mathbf u_t,\beta_t)
\\ &\quad\times f(\boldsymbol z_t
\mid\boldsymbol y_t,\boldsymbol a_t,
\boldsymbol L_t;\mathbf u_t).
\end{aligned}
\label{eq:supp-trajectory-posterior}
\end{equation}
}
{This gives the joint posterior over the reflector-state
trajectory, MPC associations, and observation counts
used in Eq.~(18).} For the acquired MPC lists, the realized count at
each BS is determined by
$L_{t,\mathrm{obs}}^{(j)}=|\mathcal Z_t^{(j)}|$.
Accordingly, the count variables in the joint posterior
are evaluated at their observed values.

\section{Count, Association, and New-Reflector Joint Distribution}
\label{app:count-association}

This appendix derives the joint distribution of potential new-reflector states, MPC associations, and observation counts. We first establish the independent source-count model and the association distribution under exchangeable MPC ordering. We then introduce the remaining never-detected reflector population, map its detected members to canonical new-reflector slots, and marginalize the undetected PPP to obtain the joint distribution used in the main text.

\subsection{Independent Source Counts}
\label{app:independent-source-counts}

Consider a fixed set of $K_t$ physical reflector states $\boldsymbol y_t=(\boldsymbol y_{1,t},\ldots,\boldsymbol y_{K_t,t})$ and a sensing position $\mathbf u_t$. At BS $j$, let $C_{0,t}^{(j)}$ denote the clutter count, and let $D_{k,t}^{(j)}$ and $V_{k,t}^{(j)}$ denote the specular and diffuse MPC counts from reflector $k$. Conditional on the complete physical reflector states, the source counts are independent and follow
\begin{equation}
\begin{aligned}
C_{0,t}^{(j)}&\sim\operatorname{Poisson}(\mu_{\mathrm{fa},t}^{(j)}(\mathbf u_t)),\\
D_{k,t}^{(j)}&\sim\operatorname{Bernoulli}(p_{k,t}^{\mathrm{sp},(j)}(\boldsymbol y_{k,t};\mathbf u_t)),\\
V_{k,t}^{(j)}&\sim\operatorname{Poisson}(\mu_{k,t}^{\mathrm{df},(j)}(\boldsymbol y_{k,t};\mathbf u_t)).
\end{aligned}
\label{eq:supp-source-count-model}
\end{equation}
The total MPC count at BS $j$ is
\begin{equation}
L_t^{(j)}=C_{0,t}^{(j)}+\sum_{k=1}^{K_t}(D_{k,t}^{(j)}+V_{k,t}^{(j)}).
\label{eq:supp-total-count}
\end{equation}
For a source-count configuration $\boldsymbol c_t^{(j)}=(c_{0,t}^{(j)},\boldsymbol d_t^{(j)},\boldsymbol v_t^{(j)})$, where $d_{k,t}^{(j)}\in\{0,1\}$ and $v_{k,t}^{(j)}\in\mathbb N_0$, its joint probability mass is
\begin{figure*}[!t]
\normalsize
\begin{equation}
\begin{aligned}
f(\boldsymbol c_t^{(j)}\mid\boldsymbol y_t;\mathbf u_t)
={}f_{\mathrm{Pois}}(c_{0,t}^{(j)};\mu_{\mathrm{fa},t}^{(j)}(\mathbf u_t))
\prod_{k=1}^{K_t}\Big[
f_{\mathrm{Bern}}(d_{k,t}^{(j)};p_{k,t}^{\mathrm{sp},(j)}(\boldsymbol y_{k,t};\mathbf u_t))
f_{\mathrm{Pois}}(v_{k,t}^{(j)};\mu_{k,t}^{\mathrm{df},(j)}(\boldsymbol y_{k,t};\mathbf u_t))
\Big].
\end{aligned}
\label{eq:supp-source-count-mass}
\end{equation}
\end{figure*}
Here, $f_{\mathrm{Pois}}(m;\mu)$ and $f_{\mathrm{Bern}}(d;p)$ denote the Poisson and Bernoulli probability mass functions, respectively.
The sum of the independent Poisson components has mean
\begin{equation}
\Lambda_{\mathrm P,t}^{(j)}(\boldsymbol y_t;\mathbf u_t)
=\mu_{\mathrm{fa},t}^{(j)}(\mathbf u_t)+\sum_{k=1}^{K_t}\mu_{k,t}^{\mathrm{df},(j)}(\boldsymbol y_{k,t};\mathbf u_t).
\label{eq:supp-poisson-mean}
\end{equation}
Consequently, the total-count distribution is
\begin{figure*}[!t]
\normalsize
\begin{equation}
\begin{aligned}
f(L_t^{(j)}=m\mid\boldsymbol y_t;\mathbf u_t)
=\sum_{\boldsymbol d\in\{0,1\}^{K_t}}
\left[\prod_{k=1}^{K_t}f_{\mathrm{Bern}}(d_k;p_{k,t}^{\mathrm{sp},(j)}(\boldsymbol y_{k,t};\mathbf u_t))\right]
f_{\mathrm{Pois}}\left(m-\sum_{k=1}^{K_t}d_k;\Lambda_{\mathrm P,t}^{(j)}(\boldsymbol y_t;\mathbf u_t)\right),
\end{aligned}
\label{eq:supp-total-count-mass}
\end{equation}
\end{figure*}
where a Poisson probability mass at a negative integer is defined as zero.

\subsection{Exchangeable MPC Indices and Associations}
\label{app:exchangeable-associations}

Conditional on the source counts, the MPC indices at each BS are assigned according to a uniformly random permutation, independent of their delay--angle parameters. For an association vector $\boldsymbol a_t^{(j)}$ of length $L_t^{(j)}$, define its induced source counts:
\begin{equation}
\begin{aligned}
c_{0,t}^{(j)}(\boldsymbol a_t^{(j)})&=\sum_{l=1}^{L_t^{(j)}}\mathbf1\{a_{l,t}^{(j)}=(0,0)\},\\
d_{k,t}^{(j)}(\boldsymbol a_t^{(j)})&=\sum_{l=1}^{L_t^{(j)}}\mathbf1\{a_{l,t}^{(j)}=(k,\mathrm{sp})\},\\
v_{k,t}^{(j)}(\boldsymbol a_t^{(j)})&=\sum_{l=1}^{L_t^{(j)}}\mathbf1\{a_{l,t}^{(j)}=(k,\mathrm{df})\}.
\end{aligned}
\label{eq:supp-association-counts}
\end{equation}
For a fixed physical reflector indexing, define the source--mode domain indicator
\begin{figure*}[!t]
\normalsize
\begin{equation}
\chi_{\mathrm{mode},t}^{(j)}(\boldsymbol a_t^{(j)};K_t)
=\prod_{l=1}^{L_t^{(j)}}\mathbf1\left[
(b_{l,t}^{(j)}=0\land\zeta_{l,t}^{(j)}=0)
\lor(1\leq b_{l,t}^{(j)}\leq K_t,\ \zeta_{l,t}^{(j)}\in\{\mathrm{sp},\mathrm{df}\})
\right].
\label{eq:supp-source-mode-domain}
\end{equation}
\end{figure*}
The specular-uniqueness condition requires $d_{k,t}^{(j)}(\boldsymbol a_t^{(j)})\leq1$ for every reflector. Accordingly, define the per-BS association-validity indicator
\begin{equation}
\chi_{\mathrm{valid},t}^{(j)}(\boldsymbol a_t^{(j)};K_t)
=\chi_{\mathrm{mode},t}^{(j)}(\boldsymbol a_t^{(j)};K_t)
\prod_{k=1}^{K_t}\mathbf1\{d_{k,t}^{(j)}(\boldsymbol a_t^{(j)})\leq1\}.
\label{eq:supp-valid-association}
\end{equation}
For a source-count configuration $\boldsymbol c=(c_0,\boldsymbol d,\boldsymbol v)$ with $c_0+\sum_{k=1}^{K_t}(d_k+v_k)=L_t^{(j)}$, the number of association sequences with these counts is
\begin{equation}
T(\boldsymbol c)=\frac{L_t^{(j)}!}{c_0!\prod_{k=1}^{K_t}d_k!v_k!}.
\label{eq:supp-association-multiplicity}
\end{equation}
The counts induced by an association vector are collected in $\boldsymbol c_t^{(j)}(\boldsymbol a_t^{(j)})$. Exchangeable ordering assigns equal probability to all sequences with the same source counts. Hence, the joint count--association probability is
\begin{equation}
\begin{aligned}
&f(\boldsymbol a_t^{(j)},L_t^{(j)}\mid\boldsymbol y_t;\mathbf u_t)\\
&=\chi_{\mathrm{valid},t}^{(j)}(\boldsymbol a_t^{(j)};K_t)
\frac{f(\boldsymbol c_t^{(j)}(\boldsymbol a_t^{(j)})\mid\boldsymbol y_t;\mathbf u_t)}
{T(\boldsymbol c_t^{(j)}(\boldsymbol a_t^{(j)}))}.
\end{aligned}
\label{eq:supp-joint-count-association}
\end{equation}
For an invalid association vector, the joint mass is defined as zero without evaluating the quotient. Summing over all association sequences with a fixed source-count configuration recovers its source-count probability. Summing over all source-count configurations therefore gives
\begin{equation}
\sum_{m=0}^{\infty}\sum_{\boldsymbol a_t^{(j)}}
f(\boldsymbol a_t^{(j)},L_t^{(j)}=m\mid\boldsymbol y_t;\mathbf u_t)=1.
\label{eq:supp-association-normalization}
\end{equation}
Substituting the Poisson and Bernoulli probability masses into \eqref{eq:supp-joint-count-association} gives
\begin{equation}
\begin{aligned}
&f(\boldsymbol a_t^{(j)},L_t^{(j)}\mid\boldsymbol y_t;\mathbf u_t)\\
={}&\frac{\chi_{\mathrm{valid},t}^{(j)}(\boldsymbol a_t^{(j)};K_t)}{L_t^{(j)}!}
\exp\Bigl[-\mu_{\mathrm{fa},t}^{(j)}(\mathbf u_t)\\ &\qquad-\sum_{k=1}^{K_t}\mu_{k,t}^{\mathrm{df},(j)}(\boldsymbol y_{k,t};\mathbf u_t)\Bigr]\\
&\times[\mu_{\mathrm{fa},t}^{(j)}(\mathbf u_t)]^{c_{0,t}^{(j)}(\boldsymbol a_t^{(j)})}
\\ &\quad\times\prod_{k=1}^{K_t}f_{\mathrm{Bern}}\left(d_{k,t}^{(j)}(\boldsymbol a_t^{(j)});p_{k,t}^{\mathrm{sp},(j)}(\boldsymbol y_{k,t};\mathbf u_t)\right)\\
&\times\prod_{k=1}^{K_t}[\mu_{k,t}^{\mathrm{df},(j)}(\boldsymbol y_{k,t};\mathbf u_t)]^{v_{k,t}^{(j)}(\boldsymbol a_t^{(j)})}.
\end{aligned}
\label{eq:supp-explicit-association-mass}
\end{equation}
The convention $0^0=1$ applies to zero-count sources. For multiple BSs, conditional independence gives
\begin{equation}
f(\boldsymbol a_t,\boldsymbol L_t\mid\boldsymbol y_t;\mathbf u_t)
=\prod_{j=1}^{J}f(\boldsymbol a_t^{(j)},L_t^{(j)}\mid\boldsymbol y_t;\mathbf u_t).
\label{eq:supp-multibs-count-association}
\end{equation}

\subsection{Remaining Never-Detected Population and Canonical Labeling}
\label{app:undetected-ppp-labeling}

For $\boldsymbol\upsilon=(\boldsymbol\vartheta,\boldsymbol\omega)$, write $\boldsymbol y(\boldsymbol\upsilon)=(\boldsymbol\vartheta,1,\boldsymbol\omega)$. The probability that a present reflector generates no MPC at any BS during epoch $t$ is
\begin{equation}
\begin{aligned}
Q_{0,t}^{\mathrm{all}}(\boldsymbol\upsilon;\mathbf u_t)\\ &=\prod_{j=1}^{J}\Big\{
[1-p_t^{\mathrm{sp},(j)}(\boldsymbol y(\boldsymbol\upsilon);\mathbf u_t)]
\\ &\qquad\times\exp[-\mu_t^{\mathrm{df},(j)}(\boldsymbol y(\boldsymbol\upsilon);\mathbf u_t)]
\Big\}.
\end{aligned}
\label{eq:supp-no-mpc-probability}
\end{equation}
The initially never-detected reflectors form a PPP with intensity $\beta_1(\boldsymbol\upsilon)$. Independent thinning according to the current cross-BS observation outcome gives the remaining PPP intensity
\begin{equation}
\beta_{t+1}(\boldsymbol\upsilon;\mathbf u_{0:t})
=\beta_t(\boldsymbol\upsilon;\mathbf u_{0:t-1})Q_{0,t}^{\mathrm{all}}(\boldsymbol\upsilon;\mathbf u_t).
\label{eq:supp-undetected-intensity-recursion}
\end{equation}
Iterating this recursion yields
\begin{equation}
\beta_t(\boldsymbol\upsilon;\mathbf u_{0:t-1})
=\beta_1(\boldsymbol\upsilon)\prod_{v=1}^{t-1}Q_{0,v}^{\mathrm{all}}(\boldsymbol\upsilon;\mathbf u_v).
\label{eq:supp-undetected-intensity-history}
\end{equation}
The integrated intensity of the remaining never-detected population is
\begin{equation}
\Lambda_{\mathrm U,t}
=\int\beta_t(\boldsymbol\upsilon;\mathbf u_{0:t-1})\,\mathrm d\boldsymbol\upsilon.
\label{eq:supp-undetected-mean}
\end{equation}
For $q$ remaining physical reflectors, their joint count--state density is
\begin{equation}
f(N_{\mathrm U,t}=q,\boldsymbol\upsilon_{1:q};\beta_t)
=\frac{e^{-\Lambda_{\mathrm U,t}}}{q!}
\prod_{i=1}^{q}\beta_t(\boldsymbol\upsilon_i;\mathbf u_{0:t-1}).
\label{eq:supp-undetected-ppp-density}
\end{equation}
Given $N_{\mathrm U,t}=q$, consider the physically indexed reflector vector
\begin{equation}
\boldsymbol y_t^{[q]}=(\underline{\boldsymbol y}_t,\boldsymbol y(\boldsymbol\upsilon_1),\ldots,\boldsymbol y(\boldsymbol\upsilon_q)),
\qquad \widetilde K_t=\underline K_t+q.
\label{eq:supp-physical-reflector-vector}
\end{equation}
The last $q$ reflectors are physically present. Introduce temporary source labels $\widetilde b_{l,t}^{(j)}$, where $0$ denotes clutter, $1,\ldots,\underline K_t$ denote legacy reflectors, and $\underline K_t+i$ denotes never-detected physical reflector $i$. The corresponding temporary associations are $\widetilde a_{l,t}^{(j)}=(\widetilde b_{l,t}^{(j)},\widetilde\zeta_{l,t}^{(j)})$.
Conditional on $\boldsymbol y_t^{[q]}$ and $\mathbf u_t$, the source-count model and exchangeable MPC ordering in Appendix~\ref{app:independent-source-counts}--\ref{app:exchangeable-associations} give
\begin{equation}
f(\widetilde{\boldsymbol a}_t,\boldsymbol L_t\mid\boldsymbol y_t^{[q]};\mathbf u_t)
=\prod_{j=1}^{J}f(\widetilde{\boldsymbol a}_t^{(j)},L_t^{(j)}\mid\boldsymbol y_t^{[q]};\mathbf u_t),
\label{eq:supp-temporary-association-law}
\end{equation}
where each BS-specific generating mass is given by \eqref{eq:supp-explicit-association-mass}, with $K_t$ replaced by $\widetilde K_t$.
For physical reflector $i$, collect the global MPC indices of its associated observations:
\begin{equation}
\mathcal I_{i,t}(\widetilde{\boldsymbol a}_t)
=\{\iota_t(j,l):\widetilde b_{l,t}^{(j)}=\underline K_t+i\}.
\label{eq:supp-physical-mpc-group}
\end{equation}
For a nonempty group, define its initiating index $s_{i,t}=\min\mathcal I_{i,t}$. Let $\mathcal S_t^+$ denote the set of all such initiating indices, and let $i_s$ denote the unique physical reflector satisfying $s_{i_s,t}=s$.
The canonical labeling map assigns all MPCs from the same physical reflector to the slot indexed by its initiating MPC:
\begin{equation}
[\mathcal C_{\mathrm{lab},t}(\widetilde{\boldsymbol a}_t)]_l^{(j)}
=
\begin{cases}
(\widetilde b_{l,t}^{(j)},\widetilde\zeta_{l,t}^{(j)}),&\widetilde b_{l,t}^{(j)}\leq\underline K_t,\\
(\underline K_t+s_{i,t},\widetilde\zeta_{l,t}^{(j)}),&\widetilde b_{l,t}^{(j)}=\underline K_t+i.
\end{cases}
\label{eq:supp-canonical-labeling-map}
\end{equation}
For an occupied slot $s$, the physical reflector state is copied to its canonical state slot according to the mixed geometry--support density
\begin{equation}
f(\overline{\boldsymbol\upsilon}_{s,t}\mid\boldsymbol\upsilon_{i_s})
=\delta_{\mathrm D}(\overline{\boldsymbol\vartheta}_{s,t}-\boldsymbol\vartheta_{i_s})
\mathbf1\{\overline{\boldsymbol\omega}_{s,t}=\boldsymbol\omega_{i_s}\}.
\label{eq:supp-state-copy}
\end{equation}
For unoccupied slots, use the normalized auxiliary density $f_{\mathrm d,k_{t,s}}$.
Given the temporary associations and counts, the conditional distribution of the canonical state and association variables is
\begin{figure*}[!t]
\normalsize
\begin{equation}
\begin{aligned}
f(\overline{\boldsymbol y}_t,\boldsymbol a_t
\mid\widetilde{\boldsymbol a}_t,\boldsymbol L_t,q,\boldsymbol\upsilon_{1:q})
={}\mathbf1\{\boldsymbol a_t=\mathcal C_{\mathrm{lab},t}(\widetilde{\boldsymbol a}_t)\}
\prod_{s\in\mathcal S_t^+}
\left[\mathbf1\{\overline r_{s,t}=1\}
f(\overline{\boldsymbol\upsilon}_{s,t}\mid\boldsymbol\upsilon_{i_s})\right]
\prod_{s\in\{1,\ldots,M_t\}\setminus\mathcal S_t^+}
\left[\mathbf1\{\overline r_{s,t}=0\}
f_{\mathrm d,k_{t,s}}(\overline{\boldsymbol\upsilon}_{s,t})\right].
\end{aligned}
\label{eq:supp-canonical-state-kernel}
\end{equation}
\end{figure*}
The deterministic labeling map and state-copy densities ensure that every nonempty physical MPC group occupies exactly one canonical slot, while each unused slot is assigned an absent state. Summing over $\boldsymbol a_t$ and integrating the copied and auxiliary states gives one.
Multiplying the generating law by the canonical state kernel and summing over temporary associations gives the conditional distribution for the fixed physical population:
\begin{figure*}[!t]
\normalsize
\begin{equation}
\begin{aligned}
f(\overline{\boldsymbol y}_t,\boldsymbol a_t,\boldsymbol L_t
\mid\underline{\boldsymbol y}_t,q,\boldsymbol\upsilon_{1:q};\mathbf u_t)
={}\sum_{\widetilde{\boldsymbol a}_t}
f(\overline{\boldsymbol y}_t,\boldsymbol a_t
\mid\widetilde{\boldsymbol a}_t,\boldsymbol L_t,q,\boldsymbol\upsilon_{1:q})
f(\widetilde{\boldsymbol a}_t,\boldsymbol L_t
\mid\boldsymbol y_t^{[q]};\mathbf u_t).
\end{aligned}
\label{eq:supp-fixed-population-law}
\end{equation}
\end{figure*}
The sum is over temporary association vectors with the specified BS-specific list lengths. The physical PPP labels are temporary indices; their arbitrary ordering does not affect the generating law.

\subsection{PPP Marginalization and the Joint Distribution}
\label{app:ppp-marginalization}

Integrating over the random number and states of the remaining never-detected PPP gives
\begin{figure*}[!t]
\normalsize
\begin{equation}
\begin{aligned}
f(\overline{\boldsymbol y}_t,\boldsymbol a_t,\boldsymbol L_t
\mid\underline{\boldsymbol y}_t;\mathbf u_t,\beta_t)
={}\sum_{q=0}^{\infty}\int
f(\overline{\boldsymbol y}_t,\boldsymbol a_t,\boldsymbol L_t
\mid\underline{\boldsymbol y}_t,q,\boldsymbol\upsilon_{1:q};\mathbf u_t)
\frac{e^{-\Lambda_{\mathrm U,t}}}{q!}
\prod_{i=1}^{q}\beta_t(\boldsymbol\upsilon_i;\mathbf u_{0:t-1})
\,\mathrm d\boldsymbol\upsilon_{1:q}.
\end{aligned}
\label{eq:supp-ppp-population-integration}
\end{equation}
\end{figure*}
Fix a canonical state--association configuration and let $d=\sum_{s=1}^{M_t}\overline r_{s,t}$ denote the number of occupied new-reflector slots. Each occupied slot corresponds to a nonempty MPC group. For $q\geq d$, assigning distinct physical PPP members to these $d$ labeled groups has multiplicity
\begin{equation}
(q)_d=\binom qd d!=\frac{q!}{(q-d)!}.
\label{eq:supp-falling-factorial}
\end{equation}
The conditional kernel is zero for $q<d$. Since the physical PPP labels are exchangeable and the observation model depends on the reflector states rather than their temporary indices, all such assignments contribute equally after integration.
For an occupied slot, state copying gives
\begin{equation}
\int\beta_t(\boldsymbol\upsilon;\mathbf u_{0:t-1})
f(\overline{\boldsymbol\upsilon}_{s,t}\mid\boldsymbol\upsilon)
\,\mathrm d\boldsymbol\upsilon
=\beta_t(\overline{\boldsymbol\upsilon}_{s,t};\mathbf u_{0:t-1}).
\label{eq:supp-occupied-slot-intensity}
\end{equation}
Each remaining physical reflector generates no MPC at any BS and contributes $Q_{0,t}^{\mathrm{all}}$. Define the integrated zero-output intensity
\begin{equation}
\Lambda_{0,t}
=\int\beta_t(\boldsymbol\upsilon;\mathbf u_{0:t-1})
Q_{0,t}^{\mathrm{all}}(\boldsymbol\upsilon;\mathbf u_t)
\,\mathrm d\boldsymbol\upsilon.
\label{eq:supp-zero-output-intensity}
\end{equation}
Integrating the remaining physical states and summing over their possible number gives
\begin{equation}
\begin{aligned}
e^{-\Lambda_{\mathrm U,t}}
\sum_{q=d}^{\infty}\frac{(q)_d}{q!}\Lambda_{0,t}^{q-d}
&=e^{-\Lambda_{\mathrm U,t}}
\sum_{e=0}^{\infty}\frac{\Lambda_{0,t}^{e}}{e!}
\\ &=e^{-\Lambda_{\mathrm U,t}+\Lambda_{0,t}}
\\ &=e^{-\mu_{\mathrm N,t}(\mathbf u_{0:t})},
\end{aligned}
\label{eq:supp-ppp-marginalization}
\end{equation}
where
\begin{equation}
\begin{aligned}
\mu_{\mathrm N,t}(\mathbf u_{0:t})
&=\Lambda_{\mathrm U,t}-\Lambda_{0,t}
\\ &=\int\beta_t(\boldsymbol\upsilon;\mathbf u_{0:t-1})
[1-Q_{0,t}^{\mathrm{all}}(\boldsymbol\upsilon;\mathbf u_t)]
\,\mathrm d\boldsymbol\upsilon.
\end{aligned}
\label{eq:supp-first-detection-mean}
\end{equation}
This is the expected number of first-detected reflectors at epoch $t$. The occupied-slot contribution is the PPP intensity itself because its nonempty MPC group already specifies detection; no additional detection-probability factor is introduced.
The new-reflector labeling indicator is
\begin{figure*}[!t]
\normalsize
\begin{equation}
\begin{aligned}
\chi_{\mathrm{reg},t}(\overline{\boldsymbol r}_t,\boldsymbol a_t;
\underline K_t,\boldsymbol L_t)
={}\chi_{\mathrm{can},t}(\boldsymbol a_t;\underline K_t,\boldsymbol L_t)
\prod_{s=1}^{M_t}
\mathbf1\left\{\overline r_{s,t}
=\mathbf1[b_{l_{t,s},t}^{(j_{t,s})}=k_{t,s}]\right\}.
\end{aligned}
\label{eq:supp-new-labeling-indicator}
\end{equation}
\end{figure*}
Here, $\chi_{\mathrm{can},t}$ is the canonical source-domain indicator defined in the main text. It enforces the source--mode domains and minimum-index constraints, while the product enforces consistency between each slot's existence state and its initiating MPC. Assignments to absent or zero-rate sources have zero generating mass under the source-count model.
Combining the PPP marginalization, canonical labeling, and per-BS source-count distributions yields
{\begin{figure*}[!t]
\normalsize
\begin{equation}
\label{appendix:eq:canonical-new-state-count-joint}
\begin{aligned}
f(\overline{\boldsymbol y}_t,\boldsymbol a_t,\boldsymbol L_t
 \mid\underline{\boldsymbol y}_t;\mathbf u_t,\beta_t)
&=\frac{\exp[-\mu_{\mathrm N,t}(\mathbf u_{0:t})]}{\prod_{j=1}^{J}L_t^{(j)}!}
 \chi_{\mathrm{reg},t}(\overline{\boldsymbol r}_t,\boldsymbol a_t;
 \underline K_t,\boldsymbol L_t)
 \chi_{\mathrm{sp},t}(\boldsymbol a_t;K_t,\boldsymbol L_t)
 \prod_{\substack{1\le s\le M_t\\\overline r_{s,t}=1}}
 \beta_t(\overline{\boldsymbol\upsilon}_{s,t};\mathbf u_{0:t-1})\\
&\hspace{0.5em}\times
 \prod_{\substack{1\le s\le M_t\\\overline r_{s,t}=0}}
 f_{\mathrm d,k_{t,s}}(\overline{\boldsymbol\upsilon}_{s,t})
 \prod_{j=1}^{J}\Bigg\{
 \exp\!\left[-\mu_{\mathrm{fa},t}^{(j)}(\mathbf u_t)
 -\sum_{k=1}^{K_t}\mu_{k,t}^{\mathrm{df},(j)}(\boldsymbol y_{k,t};\mathbf u_t)\right]\\
&\hspace{0.5em}\times
 \prod_{\substack{1\le l\le L_t^{(j)}\\b_{l,t}^{(j)}=0}}
 \mu_{\mathrm{fa},t}^{(j)}(\mathbf u_t)
 \prod_{\substack{1\le k\le K_t\\d_{k,t}^{(j)}(\boldsymbol a_t^{(j)})=0}}
 [1-p_{k,t}^{\mathrm{sp},(j)}(\boldsymbol y_{k,t};\mathbf u_t)]
 \prod_{k=1}^{K_t}
 \prod_{\substack{1\le l\le L_t^{(j)}\\a_{l,t}^{(j)}=(k,\mathrm{sp})}}
 p_{k,t}^{\mathrm{sp},(j)}(\boldsymbol y_{k,t};\mathbf u_t)\\
&\hspace{0.5em}\times\prod_{k=1}^{K_t}
 \prod_{\substack{1\le l\le L_t^{(j)}\\a_{l,t}^{(j)}=(k,\mathrm{df})}}
 \mu_{k,t}^{\mathrm{df},(j)}(\boldsymbol y_{k,t};\mathbf u_t)\Bigg\}.
\end{aligned}
\end{equation}
\end{figure*}}
Here, $\boldsymbol y_t=(\underline{\boldsymbol y}_t,\overline{\boldsymbol y}_t)$, $\overline{\boldsymbol\upsilon}_{s,t}=(\overline{\boldsymbol\vartheta}_{s,t},\overline{\boldsymbol\omega}_{s,t})$, and $K_t=\underline K_t+M_t$. The occupied-slot PPP intensities, unoccupied-slot auxiliary densities, and per-BS source-count terms jointly specify the new-reflector states, MPC associations, and observation counts. {This is the joint distribution used in the main text of Eq (19).}

\section{Formulation of Factors and Bayesian Inference}
\label{app:factor-assembly}

We derive the factorization in the main text by combining
the joint count--association distribution with the
conditional MPC parameter density. The derivation starts
from the trajectory posterior, extracts a common clutter
reference, and groups the remaining terms by reflector
and MPC.
From \eqref{eq:supp-trajectory-posterior}, the trajectory
posterior is
\begin{figure*}[!t]
\normalsize
\begin{equation}
\begin{aligned}
f(\boldsymbol y_{0:n},\boldsymbol a_{1:n},
\boldsymbol L_{1:n}\mid\boldsymbol z_{1:n};\mathbf u_{0:n})
\propto f(\boldsymbol y_0)
\prod_{t=1}^{n}
f_{\mathrm{tr}}(\underline{\boldsymbol y}_t
\mid\boldsymbol y_{t-1})
f(\overline{\boldsymbol y}_t,\boldsymbol a_t,\boldsymbol L_t
\mid\underline{\boldsymbol y}_t;\mathbf u_t,\beta_t)
f(\boldsymbol z_t\mid\boldsymbol y_t,\boldsymbol a_t,
\boldsymbol L_t;\mathbf u_t).
\end{aligned}
\label{eq:supp-factorization-start}
\end{equation}
\end{figure*}
For each epoch, define the observation-related product
\begin{equation}
\begin{aligned}
\Phi_t
={}f(\overline{\boldsymbol y}_t,\boldsymbol a_t,\boldsymbol L_t
\mid\underline{\boldsymbol y}_t;\mathbf u_t,\beta_t)
f(\boldsymbol z_t\mid\boldsymbol y_t,\boldsymbol a_t,
\boldsymbol L_t;\mathbf u_t).
\end{aligned}
\label{eq:supp-observation-product}
\end{equation}
We next expand this product using the joint count--association
distribution derived in Appendix B and the conditional
MPC parameter density. For clarity, the latter is
\begingroup
\thinmuskip=1mu
\thickmuskip=2mu
\begin{figure*}[!t]
\normalsize
\begin{equation}
\label{appendix:eq:epoch-parameter-density-expanded}
f(\boldsymbol z_t\mid\boldsymbol y_t,\boldsymbol a_t,
 \boldsymbol L_t;\mathbf u_t)
=\prod_{j=1}^{J}
 \prod_{\substack{1\le l\le L_t^{(j)}\\b_{l,t}^{(j)}=0}}
 \tfrac{\kappa_t^{(j)}(\boldsymbol z_{t,l}^{(j)};\mathbf u_t)}
 {\mu_{\mathrm{fa},t}^{(j)}(\mathbf u_t)}
 \prod_{k=1}^{K_t}
 \prod_{\substack{1\le l\le L_t^{(j)}\\a_{l,t}^{(j)}=(k,\mathrm{sp})}}
 f_{\mathrm{sp},k,t}^{(j)}
 (\boldsymbol z_{t,l}^{(j)}\mid\boldsymbol\vartheta_{k,t};\mathbf u_t)
 \prod_{k=1}^{K_t}
 \prod_{\substack{1\le l\le L_t^{(j)}\\a_{l,t}^{(j)}=(k,\mathrm{df})}}
 \tfrac{\lambda_{k,t}^{\mathrm{df},(j)}
 (\boldsymbol z_{t,l}^{(j)}\mid\boldsymbol y_{k,t};\mathbf u_t)}
 {\mu_{k,t}^{\mathrm{df},(j)}(\boldsymbol y_{k,t};\mathbf u_t)}.
\end{equation}
\end{figure*}
\endgroup

\paragraph{1) Extraction of the common clutter reference.}
For $\mu_{\mathrm{fa},t}^{(j)}(\mathbf u_t)>0$, define
the normalized clutter parameter density
\begin{equation}
f_{\mathrm{fa},t}^{(j)}(\boldsymbol z;\mathbf u_t)
=\frac{\kappa_t^{(j)}(\boldsymbol z;\mathbf u_t)}
{\mu_{\mathrm{fa},t}^{(j)}(\mathbf u_t)}.
\label{eq:supp-clutter-reference-density}
\end{equation}
Let
$N_{\mathrm{fa},t}^{(j)}
=\sum_{l=1}^{L_t^{(j)}}\mathbf1\{b_{l,t}^{(j)}=0\}$
denote the clutter count at BS $j$. The clutter count
and parameter contributions combine as
\begin{equation}
\begin{aligned}
&[\mu_{\mathrm{fa},t}^{(j)}(\mathbf u_t)]^{N_{\mathrm{fa},t}^{(j)}}
\prod_{\substack{1\leq l\leq L_t^{(j)}\\b_{l,t}^{(j)}=0}}
\frac{\kappa_t^{(j)}(\boldsymbol z_{t,l}^{(j)};\mathbf u_t)}
{\mu_{\mathrm{fa},t}^{(j)}(\mathbf u_t)}
\\ &=\prod_{\substack{1\leq l\leq L_t^{(j)}\\b_{l,t}^{(j)}=0}}
\kappa_t^{(j)}(\boldsymbol z_{t,l}^{(j)};\mathbf u_t).
\end{aligned}
\label{eq:supp-clutter-reference-extraction}
\end{equation}
For a physical reflector $k$, the count-and-mode
contribution associated with MPC $l$ is represented by
\begin{equation}
\begin{aligned}
&h_{1,k,l,t}^{(j)}
(\boldsymbol y_{k,t},a_{l,t}^{(j)};\mathbf u_t)\\
={}&
\begin{cases}
1,&b_{l,t}^{(j)}\neq k,\\
0,&b_{l,t}^{(j)}=k,\ r_{k,t}=0,\\
\dfrac{p_{k,t}^{\mathrm{sp},(j)}(\boldsymbol y_{k,t};\mathbf u_t)}
{\mu_{\mathrm{fa},t}^{(j)}(\mathbf u_t)},
&b_{l,t}^{(j)}=k,\ r_{k,t}=1,\ \zeta_{l,t}^{(j)}=\mathrm{sp},\\
\dfrac{\mu_{k,t}^{\mathrm{df},(j)}(\boldsymbol y_{k,t};\mathbf u_t)}
{\mu_{\mathrm{fa},t}^{(j)}(\mathbf u_t)},
&b_{l,t}^{(j)}=k,\ r_{k,t}=1,\ \zeta_{l,t}^{(j)}=\mathrm{df},\\
0,&\text{otherwise}.
\end{cases}
\end{aligned}
\label{eq:supp-count-matching-factor}
\end{equation}
The corresponding parameter contribution is
\begin{equation}
\begin{aligned}
&h_{2,k,l,t}^{(j)}
(\boldsymbol y_{k,t},a_{l,t}^{(j)};
\boldsymbol z_{t,l}^{(j)},\mathbf u_t)\\
={}&
\begin{cases}
\dfrac{f_{\mathrm{sp},k,t}^{(j)}
(\boldsymbol z_{t,l}^{(j)}
\mid\boldsymbol\vartheta_{k,t};\mathbf u_t)}
{f_{\mathrm{fa},t}^{(j)}(\boldsymbol z_{t,l}^{(j)};\mathbf u_t)},
&a_{l,t}^{(j)}=(k,\mathrm{sp}),\\[1.2ex]
\dfrac{f_{\mathrm{df},k,t}^{(j)}
(\boldsymbol z_{t,l}^{(j)}
\mid\boldsymbol y_{k,t};\mathbf u_t)}
{f_{\mathrm{fa},t}^{(j)}(\boldsymbol z_{t,l}^{(j)};\mathbf u_t)},
&a_{l,t}^{(j)}=(k,\mathrm{df}),\\[1.2ex]
1,&\text{otherwise}.
\end{cases}
\end{aligned}
\label{eq:supp-parameter-matching-factor}
\end{equation}
On positive-probability branches, their product defines
the local matching factor
\begin{equation}
h_{k,l,t}^{(j)}
=h_{1,k,l,t}^{(j)}h_{2,k,l,t}^{(j)}.
\label{eq:supp-combined-matching-factor}
\end{equation}
For a specular assignment, this product becomes
\begin{equation}
h_{k,l,t}^{(j)}
=
\frac{
p_{k,t}^{\mathrm{sp},(j)}(\boldsymbol y_{k,t};\mathbf u_t)
f_{\mathrm{sp},k,t}^{(j)}
(\boldsymbol z_{t,l}^{(j)}
\mid\boldsymbol\vartheta_{k,t};\mathbf u_t)}
{\kappa_t^{(j)}(\boldsymbol z_{t,l}^{(j)};\mathbf u_t)}.
\label{eq:supp-specular-matching-ratio}
\end{equation}
For a diffuse assignment, using
$\lambda_{k,t}^{\mathrm{df},(j)}
=\mu_{k,t}^{\mathrm{df},(j)}
f_{\mathrm{df},k,t}^{(j)}$, it becomes
\begin{equation}
h_{k,l,t}^{(j)}
=
\frac{
\lambda_{k,t}^{\mathrm{df},(j)}
(\boldsymbol z_{t,l}^{(j)}
\mid\boldsymbol y_{k,t};\mathbf u_t)}
{\kappa_t^{(j)}(\boldsymbol z_{t,l}^{(j)};\mathbf u_t)}.
\label{eq:supp-diffuse-matching-ratio}
\end{equation}
For an MPC assigned to another source, the combined
matching factor equals one.
Thus, for each BS, the clutter and reflector-generated
MPC contributions can be collected as
\begin{figure*}[!t]
\normalsize
\begin{equation}
\begin{aligned}
\prod_{\substack{1\leq l\leq L_t^{(j)}\\b_{l,t}^{(j)}=0}}
\kappa_t^{(j)}(\boldsymbol z_{t,l}^{(j)};\mathbf u_t)
\prod_{k=1}^{K_t}\prod_{l=1}^{L_t^{(j)}}h_{k,l,t}^{(j)}
=
\prod_{l=1}^{L_t^{(j)}}
\kappa_t^{(j)}(\boldsymbol z_{t,l}^{(j)};\mathbf u_t)
\prod_{k=1}^{K_t}
\prod_{\substack{1\leq l\leq L_t^{(j)}\\b_{l,t}^{(j)}=k}}
h_{k,l,t}^{(j)}.
\end{aligned}
\label{eq:supp-mpc-reference-factorization}
\end{equation}
\end{figure*}
The right-hand side uses one clutter intensity reference
for every MPC, while the matching factors correct this
reference for MPCs assigned to reflectors.

\paragraph{2) Construction of the initiating factors for new reflectors.}

For a new slot $s$, let $k_{t,s}=\underline K_t+s$.
Its initiating MPC has global index $s$ and is denoted by
$(j_{t,s},l_{t,s})$. The count-and-existence contribution
of this MPC is
\begin{equation}
\begin{aligned}
&g_{1,s,t}(\overline{\boldsymbol y}_{s,t},
a_{l_{t,s},t}^{(j_{t,s})};\mathbf u_t)\\
={}&
\begin{cases}
h_{1,k_{t,s},l_{t,s},t}^{(j_{t,s})}
(\overline{\boldsymbol y}_{s,t},
a_{l_{t,s},t}^{(j_{t,s})};\mathbf u_t),
&\overline r_{s,t}=1,\
b_{l_{t,s},t}^{(j_{t,s})}=k_{t,s},\\
1,&\overline r_{s,t}=0,\
b_{l_{t,s},t}^{(j_{t,s})}\neq k_{t,s},\\
0,&\text{otherwise}.
\end{cases}
\end{aligned}
\label{eq:supp-new-slot-count-factor}
\end{equation}
Its parameter contribution is
\begin{equation}
\begin{aligned}
&g_{2,s,t}(\overline{\boldsymbol y}_{s,t},
a_{l_{t,s},t}^{(j_{t,s})};
\boldsymbol z_{t,l_{t,s}}^{(j_{t,s})},\mathbf u_t)
\\ &={}h_{2,k_{t,s},l_{t,s},t}^{(j_{t,s})}
(\overline{\boldsymbol y}_{s,t},
a_{l_{t,s},t}^{(j_{t,s})};
\boldsymbol z_{t,l_{t,s}}^{(j_{t,s})},\mathbf u_t).
\end{aligned}
\label{eq:supp-new-slot-parameter-factor}
\end{equation}
The initiating likelihood factor is therefore
\begin{equation}
g_{s,t}=g_{1,s,t}g_{2,s,t}.
\label{eq:supp-new-slot-combined-factor}
\end{equation}
It combines the initiating MPC likelihood with the
existence state of the corresponding new slot.

\paragraph{3) Grouping the reflector-state and count terms.}

The common count contribution from clutter and the PPP
first-detection population is
\begin{equation}
C_t^{\mathrm{cnt}}(\boldsymbol L_t;\mathbf u_{0:t})
=e^{-\mu_{\mathrm N,t}(\mathbf u_{0:t})}
\prod_{j=1}^{J}
\frac{e^{-\mu_{\mathrm{fa},t}^{(j)}(\mathbf u_t)}
[\mu_{\mathrm{fa},t}^{(j)}(\mathbf u_t)]^{L_t^{(j)}}}
{L_t^{(j)}!}.
\label{eq:supp-common-count-reference}
\end{equation}
For a legacy reflector, the transition density and its
diffuse Poisson count exponential combine into
\begin{figure*}[!t]
\normalsize
\begin{equation}
\begin{aligned}
\underline q_{k,t}
(\underline{\boldsymbol y}_{k,t}
\mid\boldsymbol y_{k,t-1};\mathbf u_t)
={}f_{\mathrm{tr},k,t}
(\underline{\boldsymbol y}_{k,t}\mid\boldsymbol y_{k,t-1})
\exp\left[-\sum_{j=1}^{J}
\mu_{k,t}^{\mathrm{df},(j)}
(\underline{\boldsymbol y}_{k,t};\mathbf u_t)\right].
\end{aligned}
\label{eq:supp-legacy-state-factor}
\end{equation}
\end{figure*}
For a present new slot, its PPP intensity and diffuse
Poisson count exponential combine into
\begin{figure*}[!t]
\normalsize
\begin{equation}
\begin{aligned}
\overline q_{s,t}
(\overline{\boldsymbol y}_{s,t};\mathbf u_{0:t})
={}\beta_t(\overline{\boldsymbol\upsilon}_{s,t};
\mathbf u_{0:t-1})
\exp\left[-\sum_{j=1}^{J}
\mu_{k_{t,s},t}^{\mathrm{df},(j)}
(\overline{\boldsymbol y}_{s,t};\mathbf u_t)\right],
\quad\overline r_{s,t}=1.
\end{aligned}
\label{eq:supp-present-new-slot-factor}
\end{equation}
\end{figure*}
For an absent new slot, the corresponding factor is
\begin{equation}
\overline q_{s,t}
(\overline{\boldsymbol y}_{s,t};\mathbf u_{0:t})
=f_{\mathrm d,k_{t,s}}
(\overline{\boldsymbol\upsilon}_{s,t}),
\quad\overline r_{s,t}=0.
\label{eq:supp-absent-new-slot-factor}
\end{equation}
The diffuse count exponential equals one for an absent
reflector because its diffuse intensity is zero.
The specular Bernoulli contributions are collected into
\begin{equation}
\begin{aligned}
&\psi_{k,t}^{\mathrm{sp},(j)}
(\boldsymbol y_{k,t},\boldsymbol a_t^{(j)};\mathbf u_t)
\\ & =
\begin{cases}
1-p_{k,t}^{\mathrm{sp},(j)}
(\boldsymbol y_{k,t};\mathbf u_t),
&d_{k,t}^{(j)}(\boldsymbol a_t^{(j)})=0,\\
1,&d_{k,t}^{(j)}(\boldsymbol a_t^{(j)})=1,\\
0,&d_{k,t}^{(j)}(\boldsymbol a_t^{(j)})\geq2.
\end{cases}
\end{aligned}
\label{eq:supp-specular-factor}
\end{equation}
This factor accounts for missed specular detections and
enforces the at-most-one specular MPC constraint.
The canonical labeling indicator is
\begin{equation}
\begin{aligned}
&\chi_{\mathrm{reg},t}(\overline{\boldsymbol r}_t,\boldsymbol a_t;
\underline K_t,\boldsymbol L_t)\\
={}&\chi_{\mathrm{can},t}(\boldsymbol a_t;\underline K_t,\boldsymbol L_t)
\prod_{s=1}^{M_t}
\mathbf1\left\{\overline r_{s,t}
=\mathbf1[b_{l_{t,s},t}^{(j_{t,s})}=k_{t,s}]\right\}.
\end{aligned}
\label{eq:supp-registration-decomposition}
\end{equation}
The initiating-MPC consistency condition in this expression
is already incorporated into $g_{1,s,t}$. Consequently,
the remaining association-domain factor in the final
factorization is $\chi_{\mathrm{can},t}$.

\paragraph{4) Assembly of the epoch-wise factors.}

The common multiplier follows by combining the clutter
count contribution with the clutter parameter densities.
Using $\mu_{\mathrm{fa},t}^{(j)}
f_{\mathrm{fa},t}^{(j)}(\boldsymbol z;\mathbf u_t)
=\kappa_t^{(j)}(\boldsymbol z;\mathbf u_t)$ gives
\begin{equation}
\begin{aligned}
C_t^{\mathrm{all}}(\boldsymbol z_t,\boldsymbol L_t;\mathbf u_{0:t})
={}&e^{-\mu_{\mathrm N,t}(\mathbf u_{0:t})}\\
&\times\prod_{j=1}^{J}
\left[
\frac{e^{-\mu_{\mathrm{fa},t}^{(j)}(\mathbf u_t)}}
{L_t^{(j)}!}
\prod_{l=1}^{L_t^{(j)}}
\kappa_t^{(j)}(\boldsymbol z_{t,l}^{(j)};\mathbf u_t)
\right].
\end{aligned}
\label{eq:supp-common-observation-multiplier}
\end{equation}
For each new slot $s$, its initiating MPC is included
in $g_{s,t}$. By the minimum-index constraint in
$\chi_{\mathrm{can},t}$, all other MPCs assigned to this
reflector have global indices greater than $s$. Their
matching contributions are therefore collected as
\begin{equation}
\prod_{j=1}^{J}
\prod_{\substack{1\leq l\leq L_t^{(j)}\\
\iota_t(j,l)>s}}
h_{k_{t,s},l,t}^{(j)}.
\label{eq:supp-new-slot-subsequent-matching}
\end{equation}
Collecting the common terms, legacy-reflector terms,
and new-slot terms, the epoch contribution becomes
\begin{figure*}[!t]
\normalsize
\begin{equation}
\begin{aligned}
\mathcal B_t(\boldsymbol y_t,\boldsymbol y_{t-1},
\boldsymbol a_t,\boldsymbol z_t,\boldsymbol L_t;\mathbf u_{0:t})
={}&C_t^{\mathrm{all}}
(\boldsymbol z_t,\boldsymbol L_t;\mathbf u_{0:t})
\chi_{\mathrm{can},t}
(\boldsymbol a_t;\underline K_t,\boldsymbol L_t)\\
&\times\prod_{k=1}^{\underline K_t}
\left[
\underline q_{k,t}
\prod_{j=1}^{J}\prod_{l=1}^{L_t^{(j)}}
h_{k,l,t}^{(j)}
\right]
\prod_{s=1}^{M_t}
\left[
\overline q_{s,t}g_{s,t}
\prod_{j=1}^{J}
\prod_{\substack{1\leq l\leq L_t^{(j)}
\iota_t(j,l)>s}}
h_{k_{t,s},l,t}^{(j)}
\right]\\
&\times\prod_{j=1}^{J}\prod_{k=1}^{K_t}
\psi_{k,t}^{\mathrm{sp},(j)}
(\boldsymbol y_{k,t},\boldsymbol a_t^{(j)};\mathbf u_t).
\end{aligned}
\label{eq:supp-epoch-factor-product}
\end{equation}
\end{figure*}
The arguments of the individual factors are those
specified above, with $\boldsymbol y_{k,t}$ denoting
the corresponding legacy or canonical new-slot state.
Substituting \eqref{eq:supp-epoch-factor-product} into
\eqref{eq:supp-factorization-start} gives
{\begin{figure*}[!t]
\normalsize
\begin{equation}
\begin{aligned}
f(\boldsymbol y_{0:n},\boldsymbol a_{1:n},
\boldsymbol L_{1:n}\mid\boldsymbol z_{1:n};\mathbf u_{0:n})
\propto f(\boldsymbol y_0)
\prod_{t=1}^{n}
\mathcal B_t(\boldsymbol y_t,\boldsymbol y_{t-1},
\boldsymbol a_t,\boldsymbol z_t,\boldsymbol L_t;\mathbf u_{0:t}).
\end{aligned}
\label{eq:supp-trajectory-factor-product}
\end{equation}
\end{figure*}
Expanding $\mathcal B_t$ yields the factorization
presented in the main text of Eq(21).} Each state transition,
PPP intensity, diffuse count exponential, specular
occurrence term, and MPC parameter density appears
exactly once.
The common multiplier $C_t^{\mathrm{all}}$ is independent
of the reflector states and association variables for
fixed observations and sensing positions. It can therefore
be absorbed into posterior normalization, while retaining
it preserves the corresponding predictive observation
likelihood.

\begingroup
\raggedbottom
\setlength{\parskip}{0pt}
\setlength{\intextsep}{3pt}
\setlength{\topsep}{3pt}
\section{Online Support and Reflector Management}
\label{app:support-management}
The online management procedure maintains a probabilistic
representation of reflector states and RF support as the
UAV sensing region evolves. It combines active-state
inference, frozen-support marginalization, support-grid
extension, and reflector archiving and reactivation.
Algorithm~\ref{alg:online-support-management} summarizes
the complete procedure. Let $\mathcal D_n=(\mathcal Z_{1:n},\mathbf u_{0:n})$
denote the acquired data and sensing history.
The reflector archive stores temporarily inactive
reflector hypotheses with their persistent identities
and associated geometry, existence, and RF-support beliefs.
The intensity $\beta_n$ characterizes the remaining
never-detected reflector population.

\begin{algorithm}[!t]
\small
\setlength{\parskip}{0pt}
\caption{Online Support and Reflector Management}
\label{alg:online-support-management}
\small
\setlength{\abovedisplayshortskip}{2pt}
\setlength{\belowdisplayshortskip}{2pt}
\setlength{\abovedisplayskip}{2pt}
\setlength{\belowdisplayskip}{2pt}
\begin{algorithmic}[1]
\REQUIRE  Previous map belief $\widehat f_{n-1}$,
MPC observations $\mathcal Z_n$, UAV position $\mathbf u_n$,
reference support grids $\{\mathcal G_k\}$, and an archive
of inactive reflector hypotheses with persistent identities
and stored geometry, existence, and support beliefs
\item[] \vspace{1.5pt}\textbf{I. Support-State Classification}
\STATE Identify sensing-relevant regions and retrieve
relevant archived reflectors with their stored beliefs.
\STATE {Select the Active cells of each retained
reflector $k$ using the rule above. Save the latest available
conditional-on-existence marginals of cells leaving the
Active set, and partition the reference support grid:}
\[
\begin{gathered}
\mathcal G_k=
\mathcal A_{k,n}\mathbin{\dot\cup}
\mathcal R_{k,n}\mathbin{\dot\cup}
\mathcal U_{k,n},
\\[-1mm]
\mathcal F_{k,n}=
\mathcal R_{k,n}\mathbin{\dot\cup}\mathcal U_{k,n},
\end{gathered}
\]
where $\mathcal A_{k,n}$, $\mathcal R_{k,n}$, and
$\mathcal U_{k,n}$ denote the Active, Archived, and
Unknown support-cell sets, respectively.
$\mathcal F_{k,n}$ collects the Frozen cells, comprising
Archived and Unknown cells.
\item[] \vspace{1.5pt}\textbf{II. State Extension and Reactivation}
\STATE Instantiate newly relevant Unknown cells using
a normalized extension kernel
$f_{\mathrm{ext}}(\boldsymbol\Omega_n^{\mathrm{add}}
\mid\boldsymbol y_n^{\mathrm{old}},\mathcal D_{n-1})$,
satisfying
$\sum_{\boldsymbol\Omega_n^{\mathrm{add}}}f_{\mathrm{ext}}=1$,
and reactivate Archived cells using their stored beliefs.
{The implementation initializes previously
unstored cells with independent Bernoulli priors
$\pi_{k,c}^{0}=0.5$. Repartitioning uses conditional moment
matching over retained support coordinates; freezing
marginals does not preserve all discarded correlations.}
\STATE {For the retained legacy hypotheses,
construct the frozen-support distribution}
\[
\begin{gathered}
\widehat f^{\mathrm F}(\boldsymbol\Omega_n^{\mathrm F})
=\prod_k\prod_{c\in\mathcal F_{k,n}}
f_{\mathrm{Bern}}(\omega_{k,c,n};\pi_{k,c,n}^{\mathrm F}),\\[-1mm]
\pi_{k,c,n}^{\mathrm F}=
\begin{cases}
\pi_{k,c,n}^{\mathrm R},&c\in\mathcal R_{k,n},\\
\pi_{k,c}^{0},&c\in\mathcal U_{k,n},
\end{cases}
\end{gathered}
\]
where $\omega_{k,c,n}\in\{0,1\}$ is the RF-support
indicator, $\pi_{k,c,n}^{\mathrm R}$ is the stored
conditional-on-existence probability of an Archived cell,
and $\pi_{k,c}^{0}$ is the reference prior of an Unknown cell.
$\boldsymbol\Omega_n^{\mathrm F}$ collects all Frozen
support indicators.
\item[] \vspace{1.5pt}\textbf{III. Joint Bayesian Update}
\STATE {Predict the extended legacy-state belief
and apply the joint count--association and MPC parameter
factors in Section~\ref{subsec:posterior-likelihood} of the main text, including the PPP
contribution of newly detected reflectors. Incorporate the
legacy transition, new-reflector prior, and current MPC
likelihood once each. Use the stored or reference Frozen
probabilities for legacy hypotheses; the new-reflector factor
supplies the corresponding new-state priors. Combine all BS factors
before marginalizing their shared Frozen support variables
to obtain
$\widehat f^\dagger
(\boldsymbol y_n^{\mathrm{act}},\boldsymbol a_n
\mid\mathcal D_n)$,
where $\boldsymbol y_n^{\mathrm{act}}$ contains reflector
existence, geometry, and Active support, and
$\boldsymbol a_n$ denotes the MPC source--mode associations.}
\STATE {Marginalize the source--mode associations
$\boldsymbol a_n$ to obtain the updated active-state posterior
$\widehat f_n^{\mathrm{act}}
(\boldsymbol y_n^{\mathrm{act}}\mid\mathcal D_n)$.}
\item[] \vspace{1.5pt}\textbf{IV. Posterior Projection and Archiving}
\STATE {Store the updated active-state posterior.
Newly Archived cells retain the conditional-on-existence
marginals saved at reselection, previously Archived cells
retain their stored probabilities, and Unknown cells retain
their reference priors.}
\STATE Archive reflectors outside the relevant sensing region
with persistent identities and their updated geometry,
existence, and support beliefs.
\STATE Form the stored approximate map representation
\[
\widehat f_n(\boldsymbol y_n)
=
\widehat f_n^{\mathrm{act}}
(\boldsymbol y_n^{\mathrm{act}})
\widehat f_n^{\mathrm F}
(\boldsymbol\Omega_n^{\mathrm F}).
\]
\RETURN Updated map belief $\widehat f_n$
and reflector archive.
\end{algorithmic}
\end{algorithm}
\endgroup

\section{Support-Aware Expected Information Gain}
\label{app:active-EIG}
This appendix derives the support-aware information
objective used for online waypoint selection. Starting
from the full-state future observation model in
Section~\ref{subsec:joint-EIG}, we introduce the active/frozen support
representation, construct the corresponding multi-BS
predictive distribution, and derive the active-state
expected information gain.
\subsection{Active/Frozen Support Representation}
{For waypoint evaluation at epoch $n$, we use the
Active, Archived, and Unknown cell partition selected before
the current Bayesian update according to
\ref{app:support-management}.}
Let $\boldsymbol y_n^{\mathrm{act},+}$
collect the existence and geometry variables of all
retained reflectors, including archived reflectors,
together with their Active support variables. The
remaining support variables are collected in
$\boldsymbol\Omega_n^{\mathrm F,+}$, comprising
Archived and Unknown cells.
{The superscript $+$ denotes the stored
representation after the current map update, with the
selected cell identities unchanged.}
For online information evaluation, the stored map belief
is represented by the product approximation
\begin{equation}
\begin{aligned}
&\widehat f(
\boldsymbol y_n^{\mathrm{act},+},
\boldsymbol\Omega_n^{\mathrm F,+}
\mid\mathcal D_n)\\
&\quad=
\widehat f^{\mathrm{act},+}
(\boldsymbol y_n^{\mathrm{act},+}\mid\mathcal D_n)
\widehat f^{\mathrm F}
(\boldsymbol\Omega_n^{\mathrm F,+}\mid\mathcal D_n).
\end{aligned}
\label{eq:appF-support-factorization}
\end{equation}
Here, the active-state distribution retains the joint
uncertainty in reflector existence, geometry, and Active
support. The frozen-support distribution uses the stored
probabilities of Archived cells and the prescribed
reference priors of Unknown cells, as specified in
{\ref{app:support-management}.}
{The same partition and stored probabilities
are used for all candidate positions.}
\subsection{Shared Frozen-Support Predictive Distribution}
Let $\mathcal O^+=(\boldsymbol z^+,\boldsymbol L^+)$
denote the future MPC observations at candidate position
$\mathbf u$. For a given active state and frozen-support
configuration, the full-state observation model developed
in Section~\ref{subsec:joint-EIG} provides the conditional joint distribution
of future MPC counts and delay--angle parameters,
including the contribution of the never-detected
reflector population.
The support-aware conditional predictive distribution
is obtained by marginalizing the frozen-support
configuration:
\begin{equation}
\begin{aligned}
&q_n(\mathcal O^+\mid
\boldsymbol y_n^{\mathrm{act},+};\mathbf u)\\
&=\sum_{\boldsymbol\Omega_n^{\mathrm F,+}}
\widehat f^{\mathrm F}
(\boldsymbol\Omega_n^{\mathrm F,+}\mid\mathcal D_n)
f\!\left(
\mathcal O^+
\mid
\boldsymbol y_n(
\boldsymbol y_n^{\mathrm{act},+},
\boldsymbol\Omega_n^{\mathrm F,+}),
\mathcal D_n;\mathbf u
\right).
\end{aligned}
\label{eq:appF-active-predictive-kernel}
\end{equation}
A single frozen-support configuration is shared across
all BSs when evaluating the joint observation
distribution, and is marginalized only after combining
their observation models. Thus, the prediction retains
the dependence induced by common RF-support variables
across BSs and propagation modes.
Averaging over the active-state posterior gives the
marginal predictive observation distribution
\begin{equation}
\begin{aligned}
q_n(\mathcal O^+;\mathbf u)
={}&\int
q_n(\mathcal O^+\mid
\boldsymbol y_n^{\mathrm{act},+};\mathbf u)
\\ &\quad\times\widehat f^{\mathrm{act},+}
(\boldsymbol y_n^{\mathrm{act},+}\mid\mathcal D_n)
\,\mathrm d\boldsymbol y_n^{\mathrm{act},+}.
\end{aligned}
\label{eq:appF-marginal-predictive}
\end{equation}
\newpage
\subsection{Active-State Expected Information Gain}
Using the predictive distributions in
\eqref{eq:appF-active-predictive-kernel} and
\eqref{eq:appF-marginal-predictive}, the online
information objective is defined as
\begin{equation}
\begin{aligned}
\mathcal I_n^{\mathrm{act}}(\mathbf u)
&=
I_{\widehat f}\left(
\boldsymbol y_n^{\mathrm{act},+};
\mathcal O^+
\mid\mathcal D_n;\mathbf u
\right)\\
&=
\mathbb E_{\widehat f^{\mathrm{act},+}q_n}
\left[
\log
\frac{
q_n(\mathcal O^+\mid
\boldsymbol y_n^{\mathrm{act},+};\mathbf u)}
{q_n(\mathcal O^+;\mathbf u)}
\right].
\end{aligned}
\label{eq:appF-active-EIG}
\end{equation}
Equivalently, the expectation is evaluated by summing
over future MPC count vectors and integrating their
corresponding delay--angle parameters:
\begin{equation}
\begin{aligned}
\mathcal I_n^{\mathrm{act}}(\mathbf u)
={}&
\sum_{\boldsymbol L^+\in\mathbb N_0^J}
\int
\widehat f^{\mathrm{act},+}
(\boldsymbol y_n^{\mathrm{act},+}\mid\mathcal D_n)\\
&\times q_n(\boldsymbol z^+,\boldsymbol L^+
\mid\boldsymbol y_n^{\mathrm{act},+};\mathbf u)\\
&\times\log
\frac{
q_n(\boldsymbol z^+,\boldsymbol L^+
\mid\boldsymbol y_n^{\mathrm{act},+};\mathbf u)}
{q_n(\boldsymbol z^+,\boldsymbol L^+;\mathbf u)}
\,\mathrm d\boldsymbol z^+
\,\mathrm d\boldsymbol y_n^{\mathrm{act},+}.
\end{aligned}
\label{eq:appF-active-EIG-expanded}
\end{equation}
The summation includes zero MPC counts, and the
parameter dimension at BS $j$ is
$3L^{+,(j)}$. Consequently, both detected MPC
parameters and empty observations contribute to
the information gain.
The information target comprises reflector existence,
geometry, and Active support. Archived and Unknown
support variables contribute through the predictive
observation distribution, while the never-detected
reflector population is incorporated through the
full-state prediction model. Thus, the resulting
criterion evaluates the expected information about
the retained map under the stored active/frozen
representation and provides the information term
for the waypoint selection in Section~\ref{sec:active-planning}.

\section{False-Positive Reflector Evaluation}
\label{app:fp-precision}

To complement the target-facade geometric error and
recall metrics in Section~\ref{sec:simulation}, we further evaluate the
false-positive reflector counts and precision of the
six configurations. This evaluation examines whether
the reconstructed maps recover the target facades
while avoiding spurious reflector estimates.

At sensing epoch $n$, let $N_{\mathrm{est},n}$ denote
the total number of retained estimated reflectors and
$N_{\mathrm{TP},n}=|\mathcal A_n|$ the number of
one-to-one matched target facades. The number of
false-positive (FP) reflectors and the corresponding
precision are defined as
\begin{equation}
\label{eq:fp-precision-metrics}
\begin{aligned}
N_{\mathrm{FP},n}
&=N_{\mathrm{est},n}-N_{\mathrm{TP},n},\\
P_n
&=\frac{N_{\mathrm{TP},n}}{N_{\mathrm{est},n}},
\end{aligned}
\end{equation}
where $\mathcal A_n$ is determined using the MPC-based
one-to-one target-attribution procedure described in
Section~\ref{sec:simulation}, with a minimum target-attribution fraction
of 0.5. Thus, unmatched estimated reflectors, including
additional estimates assigned to an already matched
target, are counted as false positives. Precision is
set to zero when no reflector is estimated.

\begin{figure*}[!t]
  \centering
  \includegraphics[width=\textwidth]
  {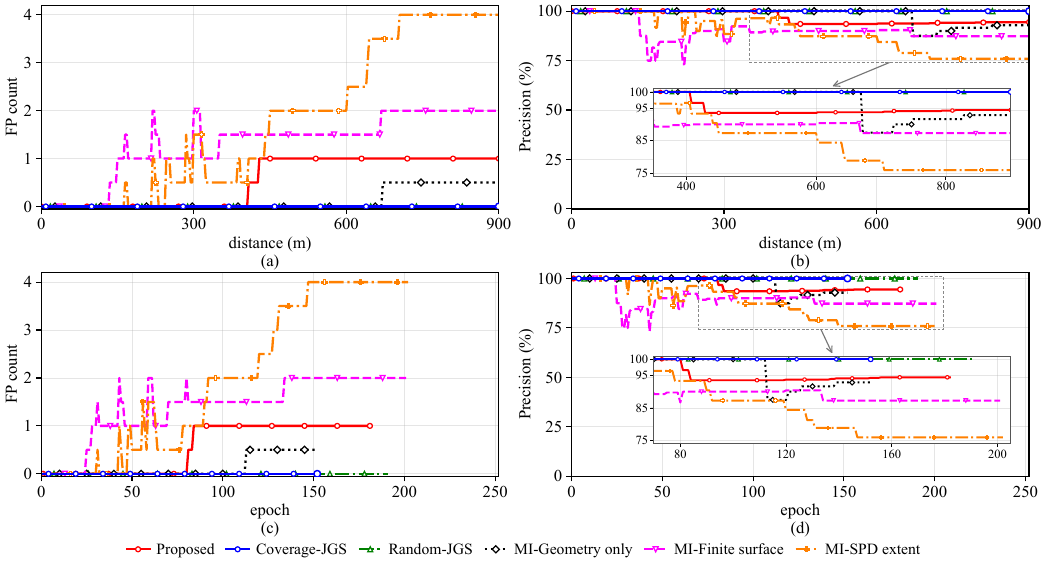}
  \caption{False-positive (FP) reflector counts and
  precision versus flight distance (top) and sensing
  epoch (bottom) for the six configurations.
  Lower FP counts and higher precision indicate
  fewer unmatched reflector estimates and a higher
  proportion of estimates attributed to the target
  facades, respectively.}
  \label{fig:fp-precision}
\end{figure*}

Figure~\ref{fig:fp-precision} shows the FP counts and
precision as functions of flight distance and sensing
epoch. The results provide complementary information
to the geometric error and recall curves. In particular,
a high precision alone does not necessarily indicate
good reconstruction, since an algorithm may achieve
few false positives simply by recovering fewer target
facades. Precision should therefore be interpreted
jointly with recall and geometric accuracy.

The results show that MAPER maintains a favorable
balance between target recovery and false-positive
suppression. In contrast, the high precision of
Coverage-JGS and Random-JGS is accompanied by
substantially lower target recall, whereas the
information-based extent baselines exhibit more
false-positive estimates as reconstruction progresses.
These comparisons further characterize the quality
of the reconstructed reflector sets beyond the
target-conditioned geometric errors.

\section{Multi-Trajectory Communication Evaluation}
\label{app:communication}

This appendix describes the communication trajectories,
beam candidate generation, prior construction, and
evaluation procedures used in Section~\ref{sec:simulation}.

\subsection{Communication Trajectories and Evaluation Setup}

{
The communication evaluation uses 20 fixed UAV
trajectories, with 10 trajectories in each region.
All trajectories are flown at a speed of 2~m/s.
For $i=0,\ldots,9$, the constant flight altitude is
$h_i=18+2(i\bmod 3)$~m, taking values of 18, 20,
and 22~m.

In Z1, the trajectories follow the example corridor
route with small lateral offsets:
\begin{equation}
\mathbf q_i^{\mathrm{Z1}}(t)
=(24.4+0.8i,-5+2t,h_i),
\qquad 0\leq t\leq30~\mathrm{s}.
\end{equation}
Each route is 60~m long, remains within
$[23,33]\times[-5,55]$~m$^2$, starts in LoS,
and crosses the geometric LoS blockage boundary of BS1.

In Z2, the trajectories follow the example route's
northward motion and smooth eastward turn.
Let $s=2t$ be the traveled distance in meters and
$\boldsymbol\delta_i=(-2+4i/9,-1.5+3i/9)$~m.
The horizontal reference route and its translated
three-dimensional trajectories are
\begin{figure*}[!t]
\normalsize
\begin{equation}
\begin{aligned}
\mathbf c(s)&=
\begin{cases}
(118,42+s),&0\leq s\leq14,\\
\bigl(122-4\cos\alpha,56+4\sin\alpha\bigr),
 &14<s\leq14+2\pi,\\
(108+s-2\pi,60),\\
 &14+2\pi<s\leq32+2\pi,
\end{cases}\\
\alpha&=(s-14)/4,\qquad
\mathbf q_i^{\mathrm{Z2}}(t)
=\begin{bmatrix}\mathbf c(2t)+\boldsymbol\delta_i\\h_i\end{bmatrix}.
\end{aligned}
\end{equation}
\end{figure*}
The straight segments and the 4~m-radius circular
turn join tangentially. Each route has length
$32+2\pi\approx38.28$~m and duration
$T_{\mathrm{Z2}}=16+\pi\approx19.14$~s;
$T_{\mathrm{Z1}}=30$~s. The Z2 routes remain within
$[114,142]\times[33,64]$~m$^2$ and have a geometric
NLoS fraction of at least 90\% with respect to BS2.
All routes maintain a horizontal clearance of at
least 2~m from buildings.
}

\subsection{Beam Codebook and Candidate Generation}

The UAV transmit codebook contains 120 codewords,
formed by 24 azimuth directions with a $15^\circ$
spacing and five elevation levels:
$-5^\circ$, $-25^\circ$, $-45^\circ$, $-65^\circ$,
and $-85^\circ$. The UAV uses a $4\times4$
half-wavelength-spaced transmit-array model, while
the BSs use fixed $8\times8$ receive-array gain
models. All BSs receive the sounding signals
concurrently. The 120 codewords therefore represent
UAV transmit beams rather than transmit--receive
beam pairs.

Tracking constructs its local candidate list by
sorting the codewords according to the inner product
between their three-dimensional steering directions
and the currently active beam direction. The first
$K=8$ codewords are selected, including the incumbent.
A fixed codeword-index order resolves ties.
For Map+tracking, each estimated reflector contributes
candidate-beam scores based on its geometric posterior
and RF-support probabilities. The geometric posterior
is represented by seven weighted samples: its mean
and six covariance-based perturbations. Specular
reflection directions are predicted from the
corresponding virtual-anchor geometry. Their
contributions are accumulated over the 120 transmit
codewords using the transmit-array gain, geometric
path loss, and RF-support probability. The codewords
are ranked by the resulting scores.

\subsection{BIM Construction and Candidate Fusion}

For each reconstructed map, BIM+tracking obtains candidate directions from historical
beam-power measurements collected at the UAV acquisition
positions along the corresponding active reconstruction
trajectory.
Thus, BIM and Map use spatial information collected
along the same trajectory but in different forms:
BIM stores position-indexed beam-power measurements,
whereas Map maintains reflector geometry and
RF-support beliefs inferred from MPC observations.
The BIM database remains fixed during communication
evaluation.

The historical sounding records contain the UAV
acquisition positions and the corresponding beam
powers for the four BSs and 120 transmit codewords.
At a query position $\mathbf q$, BIM selects the
four nearest spatial samples using Euclidean distance.
The interpolated linear power for codeword $k$ is
\begin{equation}
\widehat P_k(\mathbf q)
=
\sum_{i\in\mathcal N_4(\mathbf q)}w_iP_{i,k},
\end{equation}
where
\begin{equation}
w_i=
\frac{\max(\|\mathbf q-\mathbf q_i\|,0.25)^{-2}}
{\displaystyle\sum_{j\in\mathcal N_4(\mathbf q)}
\max(\|\mathbf q-\mathbf q_j\|,0.25)^{-2}}.
\end{equation}
The resulting codewords are ranked by interpolated
linear power.  Let
$\mathcal C_{\mathrm{local}}$ denote the ordered
Tracking list and $\mathcal C_{\mathrm{prior}}$
the ordered BIM or map-based prior list. The two
lists are alternately traversed, starting with
$\mathcal C_{\mathrm{local}}$. Duplicate codewords
are discarded while preserving their first
occurrence, and the first $K=8$ unique codewords
form the candidate set. After probing, the next
active codeword is selected from the measured
powers of the probed candidates, and the local
list is updated for the next management round.
 Tracking+backup follows
the ordinary Tracking rule but replaces one
eight-beam round with a full 120-beam sweep
every 3.5~s. Each replacement therefore adds
112 probes relative to the ordinary round.

\subsection{Evaluation Metrics and Aggregation}

At each ordinary decision, the serving BS is fixed
to BS1 in Z1 and BS2 in Z2. Let $P_n^\star$
denote the maximum received power among the
120 codewords and $N_0$ the receiver noise power.
A decision is serviceable if
\begin{equation}
10\log_{10}(P_n^\star/N_0)\geq5~\mathrm{dB}.
\end{equation}
Candidate coverage $C_{\mathrm{1dB}}$ is the fraction
of serviceable ordinary decisions for which the
candidate set contains a beam within 1~dB of
the full-codebook optimum:
\begin{equation}
C_{\mathrm{1dB}}
=
\frac{
\displaystyle\sum_n
\mathbf 1_{\mathrm{serv},n}
\mathbf 1\!\left[
10\log_{10}
\frac{P_n^\star}
{\max_{k\in\mathcal C_n}P_{n,k}}
\leq1
\right]
}{
\displaystyle\sum_n\mathbf 1_{\mathrm{serv},n}
},
\end{equation}
where $\mathbf 1_{\mathrm{serv},n}$ indicates
a serviceable ordinary decision and $\mathcal C_n$
is its candidate set. Initial acquisition and
recovery scans are excluded from this calculation.
The candidate set is evaluated before recovery.
A zero denominator is reported as undefined.
The actual probing occupancy is calculated from
the total probing airtime within each trajectory:
\begin{equation}
\mathrm{Occupancy}
=
100\frac{
\displaystyle\sum_e
\left|[t_e^{\mathrm{start}},t_e^{\mathrm{end}})
\cap[0,{T_{\mathrm Z}})\right|
}{{T_{\mathrm Z}}},
\end{equation}
where {$T_{\mathrm Z}$ denotes the duration
of a trajectory in region $\mathrm Z\in\{\mathrm{Z1},\mathrm{Z2}\}$,}
the sum includes initial acquisition,
ordinary probing, periodic full-codebook scans,
and recovery scans. The 2~ms control delay is
excluded, and each beam probe occupies 0.125~ms.
Thus, the nominal ordinary probing budget is
\[
\frac{8\times0.125}{20}\times100\%=5\%,
\]
whereas additional scans increase the actual
probing occupancy.

The time-weighted 95th percentile of active-beam
loss is calculated separately for each
map--trajectory--ray-tracing run. The duration
$T_{>1\mathrm{dB}}$ is the total time within
$[0,{T_{\mathrm Z}})$~s for which the active-beam loss strictly
exceeds 1~dB. Intervals without a valid active
beam retain their outage loss in the calculation.

\FloatBarrier


\begin{thebibliography}{10}
\providecommand{\url}[1]{\texttt{#1}}
\providecommand{\urlprefix}{URL }
\providecommand{\bibinfo}[2]{#2}

\bibitem{wang2025lae}
Wang Y, et~al.
\newblock Toward realization of low-altitude economy networks: Core architecture, integrated technologies, and future directions.
\newblock IEEE Trans. Cogn. Commun. Netw., 2025, 11: 2788--2820

\bibitem{geraci2022future}
Geraci G, et~al.
\newblock What will the future of {UAV} cellular communications be? {A} flight from {5G} to {6G}.
\newblock IEEE Commun. Surveys Tuts., 2022, 24: 1304--1335

\bibitem{alkhateeb2023deepsense}
Alkhateeb A, et~al.
\newblock {DeepSense 6G}: A large-scale real-world multi-modal sensing and communication dataset.
\newblock IEEE Commun. Mag., 2023, 61: 122--128

\bibitem{cheng2024som}
Cheng X, et~al.
\newblock Intelligent multi-modal sensing-communication integration: Synesthesia of machines.
\newblock IEEE Commun. Surveys Tuts., 2024, 26: 258--301

\bibitem{xu2023visionbeam}
Xu W, et~al.
\newblock Computer vision aided {mmWave} beam alignment in {V2X} communications.
\newblock IEEE Trans. Wireless Commun., 2023, 22: 2699--2714

\bibitem{jiang2023lidarbeam}
Jiang S, et~al.
\newblock {LiDAR} aided future beam prediction in real-world millimeter wave {V2I} communications.
\newblock IEEE Wireless Commun. Lett., 2023, 12: 212--216

\bibitem{hoydis2024learning}
Hoydis J, et~al.
\newblock Learning radio environments by differentiable ray tracing.
\newblock IEEE Trans. Mach. Learn. Commun. Netw., 2024, 2: 1527--1539

\bibitem{wielandner2024mimo}
Wielandner L, Venus A, Wilding T,  et~al.
\newblock {MIMO} multipath-based {SLAM} for non-ideal reflective surfaces.
\newblock In: Proceedings of 2024 27th International Conference on Information Fusion (FUSION), 2024

\bibitem{lu2024isac}
Lu S, et~al.
\newblock Integrated sensing and communications: Recent advances and ten open challenges.
\newblock IEEE Internet Things J., 2024, 11: 19094--19120

\bibitem{liu2022isac}
Liu F, et~al.
\newblock Integrated sensing and communications: Toward dual-functional wireless networks for {6G} and beyond.
\newblock IEEE J. Sel. Areas Commun., 2022, 40: 1728--1767

\bibitem{leitinger2019slam}
Leitinger E, et~al.
\newblock A belief propagation algorithm for multipath-based {SLAM}.
\newblock IEEE Trans. Wireless Commun., 2019, 18: 5613--5629

\bibitem{jiang2025fisherrf}
Jiang W, Lei B,  Daniilidis K.
\newblock {FisherRF}: Active view selection and mapping with radiance fields using {Fisher} information.
\newblock In: Proceedings of Computer Vision---ECCV 2024, volume 15071 of {\em Lecture Notes in Computer Science}, pages 422--440. Springer Nature Switzerland, 2025.
\newblock ECCV 2024; proceedings citation year 2025

\bibitem{li2025activesplat}
Li Y, et~al.
\newblock {ActiveSplat}: High-fidelity scene reconstruction through active {Gaussian} splatting.
\newblock IEEE Robot. Autom. Lett., 2025, 10: 8099--8106

\bibitem{xu2023efficient}
Xu D, et~al.
\newblock Efficient environment mapping using a commodity millimeter-wave robot.
\newblock IEEE Trans. Wireless Commun., 2023, 22: 4858--4872

\bibitem{polyzos2024bayesian}
Polyzos K~D, et~al.
\newblock Bayesian active learning for sample efficient {5G} radio map reconstruction.
\newblock IEEE Trans. Wireless Commun., 2024, 23: 19382--19396

\bibitem{chen2026uavaided}
Chen Y, et~al.
\newblock {UAV}-aided efficient informative path planning for autonomous {3D} spectrum mapping.
\newblock IEEE Trans. Cogn. Commun. Netw., 2026, 12: 1664--1677

\bibitem{gentner2016channel}
Gentner C, et~al.
\newblock Multipath assisted positioning with simultaneous localization and mapping.
\newblock IEEE Trans. Wireless Commun., 2016, 15: 6104--6117

\bibitem{mendrzik2019compas}
Mendrzik R, et~al.
\newblock Enabling situational awareness in millimeter wave massive {MIMO} systems.
\newblock IEEE J. Sel. Topics Signal Process., 2019, 13: 1196--1211

\bibitem{kim2022pmbm}
Kim H, et~al.
\newblock {PMBM}-based {SLAM} filters in {5G mmWave} vehicular networks.
\newblock IEEE Trans. Veh. Technol., 2022, 71: 8646--8661

\bibitem{li2024multiple}
Li X, Cai X, Leitinger E,  et~al.
\newblock A belief propagation algorithm for multipath-based {SLAM} with multiple map features: A {mmWave MIMO} application.
\newblock In: Proceedings of 2024 IEEE International Conference on Communications Workshops (ICC Workshops), 2024.
\newblock 269--275

\bibitem{leitinger2024cooperative}
Leitinger E, Wielandner L, Venus A,  et~al.
\newblock Multipath-based {SLAM} with cooperation and map fusion in {MIMO} systems.
\newblock In: Proceedings of 2024 58th Asilomar Conference on Signals, Systems, and Computers, 2024.
\newblock 1316--1322

\bibitem{ge2024experimental}
Ge Y, et~al.
\newblock Experimental validation of single {BS} {5G} {mmWave} positioning and mapping for intelligent transport.
\newblock IEEE Trans. Veh. Technol., 2024, 73: 16744--16757

\bibitem{rastorgueva2024endtoend}
Rastorgueva-Foi E, et~al.
\newblock Millimeter-wave radio {SLAM}: End-to-end processing methods and experimental validation.
\newblock IEEE J. Sel. Areas Commun., 2024, 42: 2550--2567

\bibitem{leitinger2023fusion}
Leitinger E, et~al.
\newblock Data fusion for multipath-based {SLAM}: Combining information from multiple propagation paths.
\newblock IEEE Trans. Signal Process., 2023, 71: 4011--4028

\bibitem{li2026adaptive}
Li X, et~al.
\newblock Adaptive multipath-based {SLAM} for distributed {MIMO} systems.
\newblock IEEE Trans. Wireless Commun., 2026, 25: 16931--16946

\bibitem{chu2022joint}
Chu X, et~al.
\newblock Joint vehicular localization and reflective mapping based on team channel-{SLAM}.
\newblock IEEE Trans. Wireless Commun., 2022, 21: 7957--7974

\bibitem{zhang2026surfaces}
Zhang T, et~al.
\newblock Diffuse scattering measurements and mechanism analysis at 8, 12, and 28 {GHz} for typical building surfaces.
\newblock npj Wirel. Technol., 2026, 2.
\newblock Article 1

\bibitem{liu2026fusion}
Liu M, et~al.
\newblock Fusion of monostatic and bistatic sensing for {ISAC}-enabled low-altitude environment mapping.
\newblock IEEE Trans. Commun., 2026, 74: 12451--12467

\bibitem{ge2020clustering}
Ge Y, et~al.
\newblock {5G SLAM} using the clustering and assignment approach with diffuse multipath.
\newblock Sensors, 2020, 20: 4656

\bibitem{wielandner2023multiple}
Wielandner L, et~al.
\newblock Multipath-based {SLAM} for non-ideal reflective surfaces exploiting multiple-measurement data association.
\newblock J. Adv. Inf. Fusion, 2023, 18: 59--77

\bibitem{zhai2025extended}
Zhai S, et~al.
\newblock Multipath-based {SLAM} exploiting extended object estimation and classification.
\newblock IEEE Trans. Wireless Commun., 2025, 24: 7029--7045

\bibitem{ge2025beyond}
Ge Y, Keskin M~F, Chen H,  et~al.
\newblock Pilot-based end-to-end radio positioning and mapping for {ISAC}: Beyond point-based landmarks.
\newblock In: Proceedings of 2025 IEEE Global Communications Conference (GLOBECOM), 2025.
\newblock 746--751

\bibitem{Turin1972}
Turin G~L, et~al.
\newblock A statistical model of urban multipath propagation.
\newblock IEEE Trans. Veh. Technol., 1972, 21: 1--9

\bibitem{Stoyan1995}
Stoyan D, Kendall W~S,  Mecke J.
\newblock Stochastic Geometry and Its Applications.
\newblock John Wiley and Sons, 2 edition, 1995

\bibitem{GarciaFernandez2023General}
Garc{\'i}a-Fern{\'a}ndez {\'A}~F, et~al.
\newblock Poisson multi-{Bernoulli} mixture filter with general target-generated measurements and arbitrary clutter.
\newblock IEEE Trans. Signal Process., 2023, 71: 1895--1906

\bibitem{DegliEsposti2007}
Degli-Esposti V, et~al.
\newblock Measurement and modeling of scattering from buildings.
\newblock IEEE Trans. Antennas Propag., 2007, 55: 143--153

\bibitem{itu2023p2040}
{International Telecommunication Union}.
\newblock Effects of building materials and structures on radiowave propagation above about 100 {MHz}.
\newblock Recommendation ITU-R P.2040-3, ITU, Geneva, Switzerland, August 2023

\bibitem{wu2024bim}
Wu D, et~al.
\newblock Environment-aware hybrid beamforming by leveraging channel knowledge map.
\newblock IEEE Trans. Wireless Commun., 2024, 23: 4990--5005

\end{thebibliography}
\end{document}